\documentclass[a4paper,fleqn]{cas-sc}

\usepackage[authoryear]{natbib}

\usepackage{subcaption}
\usepackage{tabularx}
\usepackage{float}
\usepackage{placeins}
\usepackage{tabularray}
\newcolumntype{Y}{>{\raggedright\arraybackslash}X}
\def\tsc#1{\csdef{#1}{\textsc{\lowercase{#1}}\xspace}}
\tsc{WGM}
\tsc{QE}

\begin{document}
\let\WriteBookmarks\relax

\shorttitle{Modelling Tactical and Operational Cycling Behaviours}    

\shortauthors{Xinyu Zhang, Meng Wang}   

\title [mode = title]{Modelling Tactical and Operational Behaviours of Cyclists as an Optimal Control Problem}  


\tnotetext[1]{Corresponding author} 

%

\author[1]{Xinyu Zhang}[orcid=0000-0003-3344-5551]

\cormark[1]


\ead{xinyu.zhang@tu-dresden.de}


\credit{Writing – original draft, Visualisation, Validation, Methodology, Formal analysis}

\affiliation[1]{organization={Chair of Traffic Process Automation, Dresden University of Technology},
            addressline={}, 
            city={Dresden},
            postcode={01067}, 
            state={Sachsen},
            country={Germany}}

\author[1]{Meng Wang}[orcid=0000-0001-6555-5558]

\credit{Writing – review and editing, Conceptualisation, Resources, Formal analysis, Methodology, Supervision}


\begin{abstract}
Bicycles share similarities with cars in their primarily longitudinal movement limited by kinematic constraints, while cyclist behaviour resembles that of pedestrians in many ways. While fragmented models for tactical and operational cyclist behaviours were reported in the literature, they mostly explain specific behaviours under contextual assumptions, and a generic model framework is still missing. This paper presents an optimal control-based model to simulate cyclists’ tactical and operational behaviours in a unified mathematical framework. The model assumes cyclists plan their acceleration and heading profiles to minimise anticipated costs involving cycling rules, efficiency, safety, and comfort within a finite future. This finite future can be in time, e.g.\ when cycling on a long road stretch, or in space, e.g.\ when turning onto a designated bicycle lane or stopping at a stop line. Numerical experiments are conducted to verify the model's behaviour in various scenarios of lane-keeping, obstacle avoidance, turning, interaction with traffic lights, and overtaking. By tuning the cost weights, the model can generate several plausible behaviours. Firstly, the weight of compliance with the lane-keeping rules influences the obstacle avoidance patterns of cyclists. Secondly, with the coupling of lateral and longitudinal movement, the model demonstrates the trade-off between velocity and angular velocity in turning scenarios. Thirdly, the model can simulate the tactic of low-speed coasting to await the phase change when the traffic red light is far ahead, then accelerate once it turns green to avoid stopping. Lastly, the velocity difference between the overtaking cyclist and the overtaken cyclist determines the initiation and trajectory of overtaking behaviour. The model is calibrated in a deceleration scenario with empirical trajectories, providing an initial validation of the proposed optimisation-based cyclist behaviour framework.
\end{abstract}


\begin{highlights}
\item A unified optimal-control-based framework is proposed to simultaneously simulate tactical and operational cyclist behaviour.
\item Both bicycle kinematic constraints and the coupling between lateral and longitudinal motion are explicitly considered.
\item The proposed framework captures cyclist heterogeneity through individual differences in the weighting of rule compliance, safety perception, efficiency, and comfort.
\item The model is calibrated and validated using empirical trajectory data from a deceleration scenario.
\end{highlights}

\begin{keywords}
traffic simulation\sep cyclist behaviour\sep optimal control theory\sep tactical behaviour\sep operational behaviour 
\end{keywords}

\maketitle

\section{Introduction} \label{Sec: Introduction}
Cycling is an active mode with great potential for contributing to sustainability goals. Compared to drivers, cyclists are less confined by infrastructure, exhibiting much flexibility in utilising road space and navigation. An example of this flexibility is the self-organised lane formation phenomenon \citep{guo2021bicycle}.
Despite this advantage, there is significant heterogeneity in cyclist behaviours, stemming from the diverse range of physical capacities, preferences, and motivations among cyclists \citep{hoogendoorn2016bicycle}. Modelling and predicting cyclist behaviour, especially how they make decisions for trajectory planning and control of their bicycles, enables stand-alone, bicycle-specific agents in traffic simulation, improves trajectory prediction in interactions with automated and human-driven vehicles, and provides a behavioural basis for cycling infrastructure design, policy evaluation, and traffic management.

\citet{michon1985critical} first categorises driver behaviour into the strategic level for long-term general plans, manoeuvring level for action patterns in the order of seconds, and control level for automatic actions in the order of milliseconds. \citet{twaddle2014bicycles} and \citet{gremmelmaier2023cyclist} adapt this classification to cyclist behaviours, where the strategic behaviour includes choice of route and departure time, the tactical behaviour includes short-term manoeuvres and decisions such as following, overtaking and gap acceptance, queue positioning and crossing process, and the operational behaviour covers accelerating, decelerating, following the route, and steering actions to control the bicycle. \citet{gavriilidou2019modelling} redefines the tactical level with activity-related plans and divides operational levels into the operational mental layer of path or behaviour choices within the route, and the operational physical layer of steering and pedalling. Based on this, \citet{ni2023operational} expands the operational mental layer with the perception process before path choice. The tactical level in our framework is interpreted broadly and includes not only conventional short-term manoeuvres, such as following, overtaking, and gap acceptance, but also path- and behaviour-related choices within a given route, such as selecting an obstacle-avoidance path or determining a deceleration strategy. These choices are closely related to what recent studies describe as the operational mental layer.  The operational level in this paper refers to the physical execution of these choices through acceleration, deceleration, yaw-rate or steering-related control, and speed regulation. 

Existing cyclist operational models mostly resort to the adaptation of either driver behaviour models or pedestrian behaviour models \citep{twaddle2014bicycles}. One modelling approach is to divide the lane into several smaller strips, utilising car-following models as longitudinal models and discrete lane choice models to select the strip within the lane \citep{mathew2012strip}. To adapt the time- and space-discrete cellular automata (CA) models to bicycles, \citet{yao2009behaviour} designed smaller cells for multiple road users to allow them to occupy more than one cell per time step. These adapted models can not simulate continuous lateral movements of bicycles.

Moreover, pedestrian behaviour models like Social Force Models (SFMs) \citep{helbing1995social} are less bound by lane discipline and less rule-oriented. They can simulate the flexible motions of a cyclist in the 2D plane, but do not consider the dynamic constraints of bicycles. To solve this issue, \citet{schmidt2023essential} developed a microscopic model describing bicycle interaction using SFMs with consideration of bicycle kinematics. By incorporating an appropriate floor field, \citet{treiber2022intelligent} extended the SFMs to simulate cycling traffic where lateral interaction forces are proportional to the shear of the agent’s longitudinal force. The model successfully simulates lane-free traffic and various observed self-organisation effects with increased lane widths. However, they do not capture the tactical decisions of cyclists. 

In addition to the operational behaviour mentioned above, there are a few studied on cyclists’ tactical behaviour. One study model tactical decisions as individual utility-maximization models. \citet{gavriilidou2019modelling} divided the riding space into numerous diamond grids with different attributes. A sequence of grid choice decisions is made by cyclists based on the highest utility at each time step, which is determined by cell attributes and characteristics of the cyclists. As an alternative modelling approach, game theory has been employed for utility maximisation, taking into account cyclists and other interacting road users.  \citet{schonauer2012modeling} added a tactical force vector to their social force model to model agent interactions, incorporating leader and follower roles based on the Stackelberg game concept. The leader makes his tactical decision based on the anticipation of the follower’s optimal response. The sum of the partial payoffs for both road users is used as a strategy, where conflict reduction contributes to the utilities of both sides, discomfort and travel time are regarded as separate disutility components. \citet{hoogendoorn2021game} involved a cooperative game theory in cyclists' interaction strategy that consists of cooperative, zero-acceleration, and demon opponent strategies. While gaming nature is relevant in scenarios with clear and opposing conflicts, cyclists often exhibit non-strategic behaviour (e.g.\ following habitual routes or relying on instincts). 


In summary, existing models adapting car-following and lane change models cannot accurately capture the continuous lateral flexibility or motion constraints of bicycles, while others are limited to simulating trajectories from either an operational or tactical perspective. A generic model that integrates tactical and operational layers and general realistic longitudinal and lateral trajectories remains less explored.

One approach to driver models is based on optimal control theory, which represents driving behaviour as the outcome of minimising interpretable cost spanning both tactical and operational aspects of driving behaviour. It provides a bridge between descriptive car-following or lane-changing models and purely data-driven prediction approaches. \citet{wang2014rolling} proposed a rolling-horizon optimal-control framework for driver assistance systems, in which vehicle acceleration is optimised over a finite prediction horizon under non-cooperative assumptions. \citet{zhao2020two} further extended this idea to two-dimensional vehicle movement at intersections, assuming that drivers jointly schedule steering and acceleration to minimize predicted costs, including travel time, longitudinal and lateral smoothness, and deviation from a desired terminal state. Their later work incorporated driver–driver interactions inside intersections through interaction cost terms that represent different behavioural tendencies, such as selfish or altruistic \citep{zhao2023microscopic}. Building on this line of work, our cyclist model inherits the same principle—representing cyclist behaviour as the outcome of constrained optimisation—while adapting the cost terms, constraints, and dynamics to cyclist behaviours. 

The objective of the paper is to model cyclist behaviour within a unified mathematical framework based on optimal control theory. In our model, cyclists are assumed to be cost minimisers: they predict the future based on a two-dimensional (2D) kinematic bicycle model and choose a steering angle and acceleration profile to minimise the cost function in a finite temporal or spatial future. Cyclist heterogeneity and individual preferences can be reflected by the weights of different costs involving rule-compliance, efficiency, safety, and comfort. The use of the 2D kinematic model ensures that longitudinal and lateral bicycle movements are coupled and realistic bicycle dynamics constraints are respected in the simulated behaviour. The tactical decisions of cyclists (e.g.\ obstacle avoidance strategies,  deceleration patterns and overtaking initiation) are implicitly embedded in the modelled trajectories. Face validation and model behaviour analysis of the model outcomes are performed to demonstrate the plausibility of the model behaviour. The model is calibrated in a deceleration scenario with sample trajectories observed in reality.

The paper is structured as follows. Section \ref{Sec: Optimal control-based model formulation} introduces the conceptual model, key assumptions, and kinematic motion model, and then presents the two proposed mathematical models. Section \ref{Sec: Numerical experiment design} describes the design of numerical experiments across various scenarios. Section \ref{Sec: Simulation Results} analyses the numerical results of experiments to assess the plausibility of the model. Section \ref{Sec: Calibration} presents the calibration of empirical trajectories in deceleration scenarios. Section \ref{Sec: Finding} discusses the findings of cyclist behaviour derived from the simulation study. Finally, Section \ref{Sec: Conclusions} concludes the paper and provides recommendations for future research. 

\section{Optimal control-based model formulation} \label{Sec: Optimal control-based model formulation}
In this section, the conceptual model, assumptions, and the mathematical model of cyclist behaviour are introduced.
\subsection{Conceptual model and assumptions}
\begin{figure}[pos=!tbp]
  \centering
  \vspace{-10pt}
  \includegraphics[width=0.75\textwidth]{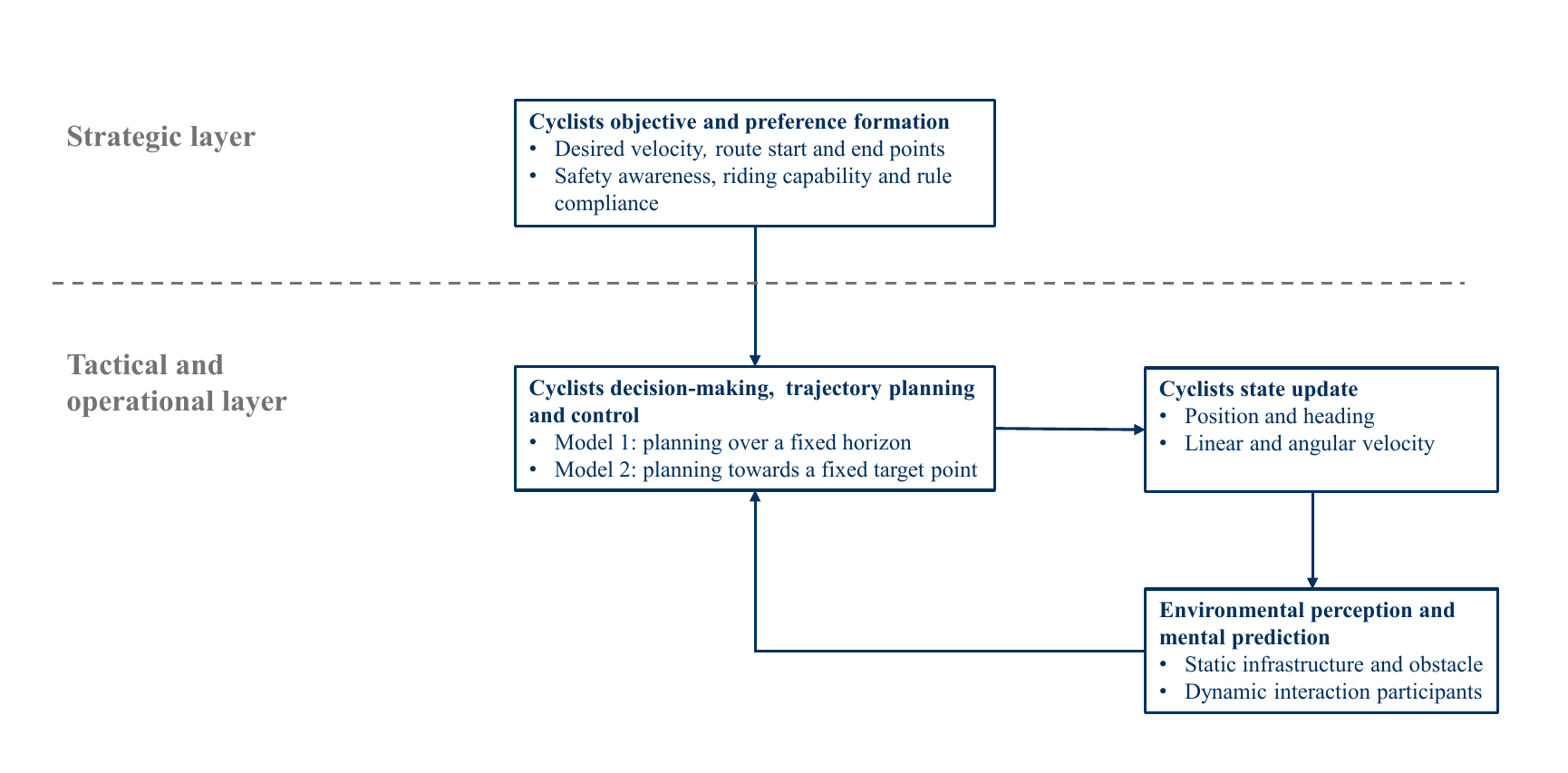}
    \vspace{-10pt}
  \caption{Conceptual model framework}\label{fig:concept}
\end{figure}

Our model focuses on the tactical and operational behaviour as shown in  Fig.~\ref{fig:concept}. The key assumption of our model is that cyclists are optimal controllers. They perceive and estimate the state of the local (cycling) environment, and use a mental model to predict the state evolution for the environment and the ego bicycle. With the mental prediction, they can simulate future scenarios and choose the best steering and acceleration trajectories simultaneously to optimise anticipated costs in a finite future horizon. These costs are incurred due to deviations from the desired speed, desired heading, desired lane position, discomfort, risk of collision, as well as violations of traffic rules, among other factors. The explicit incorporation of a cyclist motion model ensures that the generated trajectories satisfy kinematic and acceleration constraints, including bounds on speed, longitudinal acceleration, yaw rate, and centripetal acceleration.
\begin{figure}[pos=!tbp]
 \vspace{-10pt}
  \centering
  \includegraphics[width=0.75\textwidth]{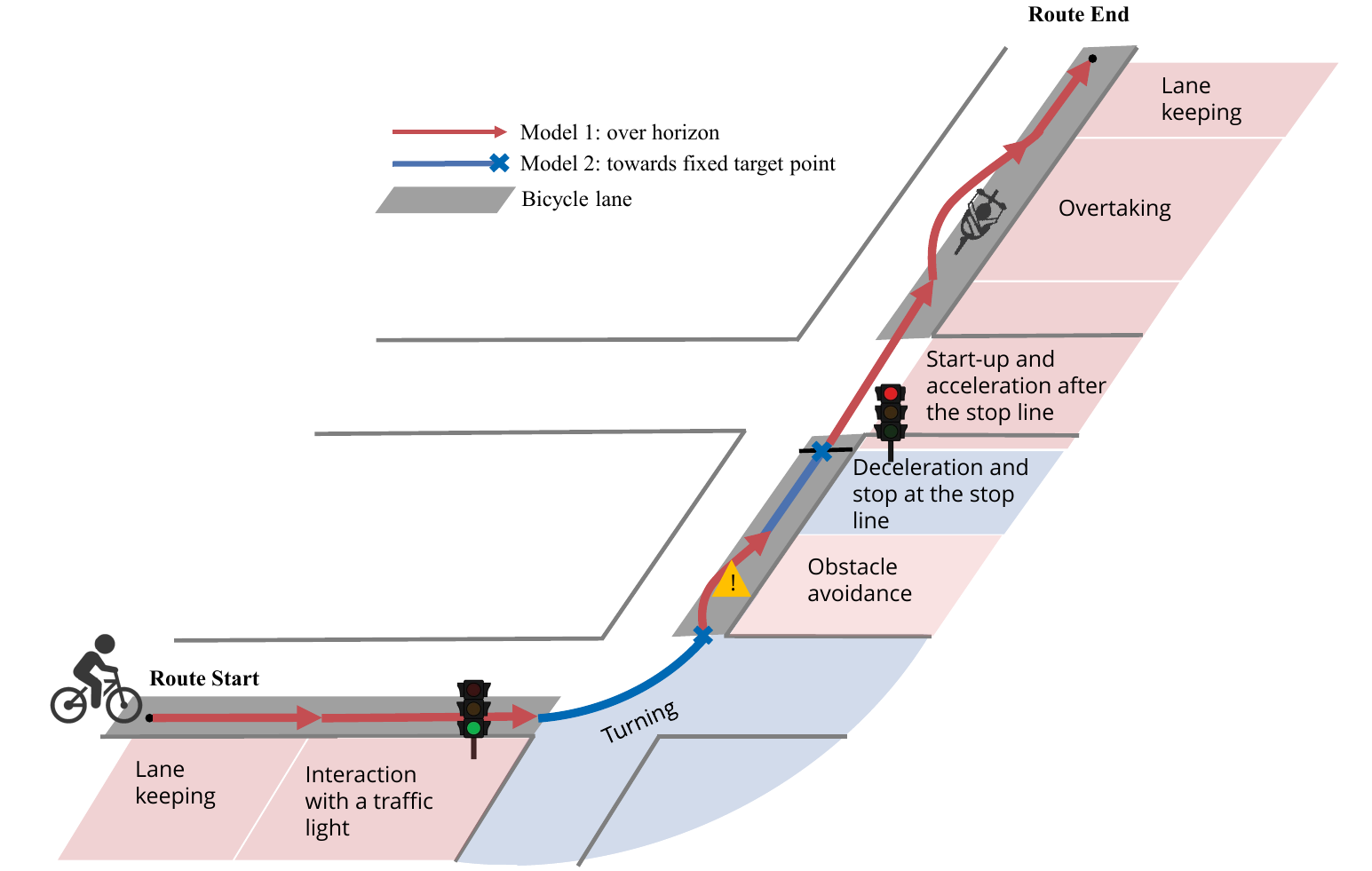}
      \vspace{-10pt}
  \caption{Scenarios of cyclist trajectory planning}\label{fig:scenarios}
   \vspace{-10pt}
\end{figure}

Cyclist behaviour at the individual level has been described as decisions regarding the use of available infrastructure and interactions with other traffic participants \citep{gavriilidou2019large}.  Building on this behavioural perspective, we consider a set of representative behaviours along the example route shown in Fig.~\ref{fig:scenarios}, which serves as the reference urban scenario for the modelling and analysis presented in this paper. The route includes several infrastructure-related interactions, together with a simplified overtaking interaction with another cyclist. This work focuses on this representative subset and tries to describe them separately within a unified mathematical modelling framework. Accordingly, we model these cyclist trajectory planning behaviours with two approaches. The first approach (Model 1) involves trajectory planning over a finite time horizon $T$, where the local environment lacks a specific, predefined target, e.g.\ in lane keeping and obstacle avoidance , as red curves with arrows in Fig.~\ref{fig:scenarios}. The second approach (Model 2) assumes cyclists plan a future trajectory towards a target point in space but with a flexible terminal time, e.g.\ in turning and deceleration scenarios (the blue curves with targets in Fig.~\ref{fig:scenarios}). Such differentiation allows us to model primary behaviours of different scenarios under a unified mathematical framework, as we will show in the ensuing. 

\subsection{Kinematic bicycle motion}
\begin{figure}[pos=!tbp]
    \centering
    \includegraphics[width=0.5\linewidth]{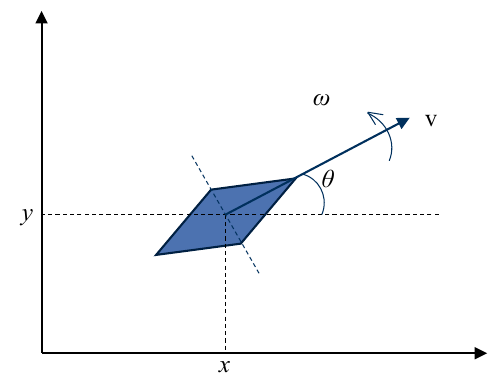}
    \caption{Unicycle model}
    \label{fig:unicycle}
\end{figure}

We employ the unicycle model to simulate the kinematic motion of a bicycle.  This model effectively captures the physical coupling of longitudinal and lateral movements as shown in Fig.~\ref{fig:unicycle}, and strikes a balance between realism and simplicity. It avoids the high computational demands of multi-body models, while preserving the rotational dynamics of two-wheelers \citep{baden2025tpk}. 
The state $\mathbf{x}$  and control  $\mathbf{u}$ variables from the perspective of a cyclist are defined as follows.
\begin{eqnarray}
 \label{eq: state variables}
\mathbf{x}(t)=\left[x(t),y(t),\theta(t),v(t)\right]^T \\
\mathbf{u}(t) = \left[ a(t), \omega (t) \right]^T
\end{eqnarray}
where $x(t)$ and $y(t)$ are the global plane coordinates of the bicycle ; $\theta(t)$ is the heading angle in rad; $v$ is the velocity. 
Linear acceleration \(a(t)\) and angular velocity \(\omega(t)\) represent the cyclist's pedalling and steering actions, corresponding to longitudinal and lateral control, respectively. 
\\
The state dynamics is described in Eq.~\ref{eq: kinematic model}. 
\begin{equation} \label{eq: kinematic model}
\frac{d\mathbf{x}(t)}{dt}= \frac{d}{dt}
\left[\begin{matrix}
x(t) \\\
y(t) \\\
\theta(t) \\\
v(t) 
\end{matrix}\right]= \left[\begin{matrix}
v(t) \cos(\theta(t))\\\
v(t) \sin(\theta(t)) \\\
\omega(t) \\\
a(t)
\end{matrix}\right] =  f(\mathbf{x}, \mathbf{u})
\end{equation} 
Lower and upper bound of on velocity, acceleration , and angular velocity are imposed as constraints to ensure the state and control variables remain within reasonable ranges, considering the physical limits of bicycles and the individual preferences and personal characteristics of cyclists. 

\subsection{Model 1: Planning over a fixed time horizon} \label{subsec:PlanningOverafixedHorizon}
As we discussed before, the modelling framework can be applied to scenarios where no obvious target point is within the cyclist's line of sight. In the first set of scenarios,  Model 1 assumes cyclists plan their trajectories in a fixed time horizon $T$ to minimise the deviation from their desired final states while minimising the physical efforts and discomfort and keeping a safety distance from obstacles in the prediction horizon. \\

The cost function of riders over the prediction horizon $T$ are defined as Eq.~\ref{eq: cost function}. 
\begin{equation} \label{eq: cost function}
\mathcal{L}_1(\mathbf{x},\mathbf{u})=\int_{t=0}^{T} \left( L_{\text{op}}(t)+ L_{\text{ln}}(t) + L_{\text{s}}(t)\right) dt +  \Phi_1(\mathbf{x}(T))
\end{equation}
The cost function $\mathcal L_1$ includes three running cost terms (operation cost $L_{\text{op}}$, lane deviation cost $L_{\text{ln}}$, and safety cost $L_{\text{s}}$) that accumulate over the prediction horizon $T$, and a terminal cost term $\Phi_1$ that reflects undesired terminal state.

\textbf{Operation cost:} The operation cost $L_{\text{op}}$ reflects physical efforts that riders make to change the bicycle motion and is specified as: 
\begin{equation} \label{eq: operation cost}
L_{\text{op}}(t)=\beta_1 a(t)^2\Delta(-a(t)) + \beta_2 a(t)^2\Delta(a(t)) + \beta_3 \left(\omega(t)v(t)\right)^2
\end{equation}
where $\Delta(\cdot)$ is a Heaviside function specified as:
\begin{equation} \label{eq: delta}
\Delta (x) = 
\begin{cases}
1, & \text{if } x \geq 0 \\
0, & \text{if } x<0 
\end{cases}
\end{equation} 
The first two terms of the operation cost penalise deceleration and acceleration with different weights. They reflect the discomfort and physical effort of riders. The third term related to the centripetal acceleration  $a_{\text{c}} = \omega v$  serves as an indicator of turning-related discomfort (Eq.~\ref{eq: operation cost}, Eq.~\ref{eq: delta}).

\begin{figure}[pos=!tbp]
    \centering
    \includegraphics[width=0.5\linewidth]{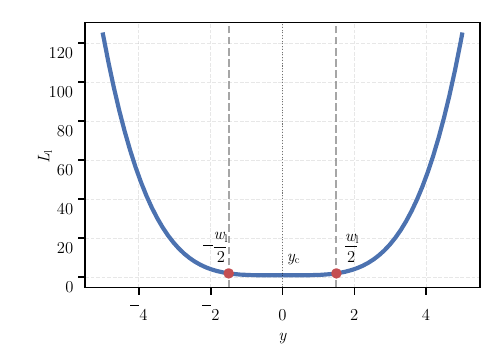}
    \caption{Lane deviation cost $L_{\text{ln}}$ (Eq.~\ref{eq: lane cost})}
     \label{fig:lane cost}
\end{figure}

\textbf{Lane deviation cost:} The lane deviation cost $L_{\text{ln}}$ representing cyclist compliance with the \textit{stay-within-lane} rule is specified as: 
\begin{equation} \label{eq: lane cost}
 L_{\text{ln}}(t)=\beta_5  \cdot \left( 1 + \left( \frac{(y(t)-y_{\text{c}})}{w_{\text{l}}/2} \right)^4 \right)
\end{equation}
where $y_{\text{c}}$ and $w_{\text{l}}$ denote centreline location and width of bicycle lane. 
The cost increases as the bicycle moves away from the lane centre. The power dependence results in a sharp increase in $L_{\text{ln}}$ for values of lateral position $y(t)$ farther from the bicycle lane (dashed line in Fig.~\ref{fig:lane cost}), while the cost difference is insignificant if the lateral position is within the lane boundary. This characteristic makes the function suitable for modelling lane rules where a sharp response is required in objective functions as the cyclist moves away from the lane while allowing flexibility in lateral position within the lane. 
\begin{figure}[pos=!tbp]
    \centering
    \includegraphics[width=0.5\linewidth]{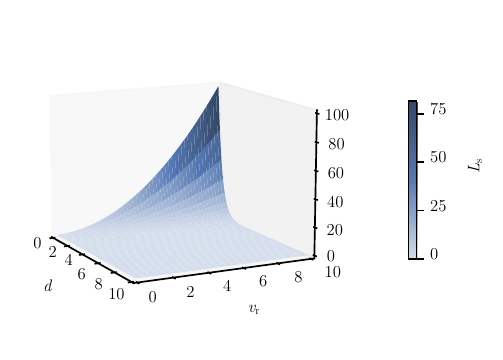} 
    \caption{Safety cost $L_{\text{s}}$ (Eq.~\ref{eq: safety equation})}
     \label{fig:L_s_1}
\end{figure}

The lane deviation cost can be straightforwardly generalised to the path deviation cost on infrastructures that do not have dedicated bicycle lanes. In such cases, we assume cyclists have a preferred path in the open space and the lane deviation cost is transferred to path deviation cost. 

\textbf{Safety cost:} The safety cost $L_{s}$ consists of two parts as follows:
\begin{equation} \label{eq: safety equation}
L_{s}(t)=\beta_4  (v_{\text{r}}(t)^2 \exp \left( -d(t) /d_{\text{s}}\right)+k \exp \left( -d(t)/d_{\text{s}}\right))
\end{equation}
where the distance $d=\sqrt{(x_{\text{obs}}(t) -x(t))^2 + (y_{\text{obs}}(t) - y(t))^2})$ is the distance between the cyclist and the obstacle. 

The first term in Eq.~\ref{eq: safety equation} captures risks due to approaching an obstacle. It depends the position of obstacles ($x_{\text{obs}}$, $y_{\text{obs}}$), the position of cyclist ($x(t))$, $y(t)$), the relative velocity components $ v_{\text{r}}$ along the line connecting the two road user's positions and minimum safety distance $d(t)$ \citep{zhao2023microscopic}. At each time step, the relative velocity is decomposed with respect to the minimum-distance direction $d(t)$ between the two rhombus boundaries. The component along  $d(t)$, denoted as $v_r(t)$, is used in the velocity-related safety cost because it is in the potential collision direction. The component velocity that is perpendicular to $d(t)$ does not contribute to this velocity-related safety term. When the distance is smaller than $d_{\text{s}}$, the function exhibits exponential growth, indicating a rapidly increased safety cost as the cyclist approaches the obstacle (Fig.~\ref{fig:L_s_1}). 

Irrespective of relative speed, risk can still arise when the cyclist is too close to the obstacle. The second term of the safety cost captures this proximity risk, thereby discouraging cycling too close to an obstacle, independent of speed. This is effective in capturing risk in overtaking/following scenarios when $ v_{\text{r}}$ can be very close to zero. $\beta_4$ and $k$ are weight factors. 

\begin{figure}[pos=!tbp]
  \centering
  \includegraphics[width=0.5\textwidth]{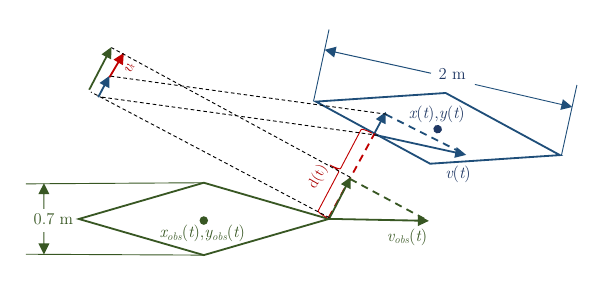}
  \caption{Bicycle geometric with diamond shape in \textbf{overtaking/following} at time t}\label{fig:diamond.pdf}
\end{figure}

During close-range interactions, such as overtaking or following, the bicycle's dimensions can affect the cyclist’s trajectory planning, especially during the initial steering-out phase and the final merging back into the original bicycle lane. Thus, we consider dimensions in our framework. The rhombus (diamond) shape has been utilised as a simplified bicycle dimension in \citet{gavriilidou2019modelling} and \citet{brunner2024microscopic}.  In Germany, a 28-inch bicycle is widely used, with a total length of 1.90 to 2.00 m and a handlebar width of 60 to 70 cm. We set both dimensions to their maximum values, with the major axis at 2 m and the minor axis at 70 cm. The relative distance is the shortest distance between two rhombuses instead of the mass point distance between two bicycles. Since the bicycle is modelled as a rigid body in the unicycle model, all parts of the bicycle share the same velocity in both magnitude and direction. The relative distance and relative velocity components $ v_{\text{r}}$ are shown in Fig.~\ref{fig:diamond.pdf}. 

The safety cost formulation is generic such that we can model cyclists' interaction with a traffic light. Inspired by the interaction force formulation with the stopping line of a red traffic light as a virtual obstacle \citep{treiber2022intelligent}, the resistance of a red light to the cyclist can be represented by Eq.~\ref{eq: safety equation}, where the speed of the traffic light is considered as zero. When the traffic light turns to green, the resistance vanishes. 

\textbf{Terminal cost:} Finally, Eq.~\ref{eq: terminal cost} represents the terminal cost $\Phi_1$ based on the deviation of the desired velocity $v_{\text{d}}$ and desired heading $\theta_{\text{d}}$. The deviation from the desired velocity in Model 1 reflects travel efficiency. 

\begin{equation} \label{eq: terminal cost}
\Phi_1(\mathbf{x}(T))=\beta_6 (v(T) - v_{\text{d}})^2 + \beta_7 (\theta(T) - \theta_{\text{d}})^2
\end{equation}

In Eq.~\ref{eq: sk function}  heaviside function $\delta(\cdot)$ represents the state of the traffic light at time t. 
\begin{equation}  \label{eq: sk function}
\Delta (t) = 
\begin{cases}
1, & \text{if traffic light is red at } t \\
0, & \text{if traffic light is green at } t 
\end{cases}
\end{equation} 
\begin{equation} \label{eq: safety equation3}
L_{\text{st}}(t)=\delta (t)\cdot L_{\text{s}}(t)
\end{equation}
\subsection{Model 2: Planning towards fixed target point}  \label{subsec:PlanningwithFixedTarget}
This model can simulate cyclist behaviours in scenarios in which they ride toward a fixed target in space, e.g.\ a stop line or the centre of the target lane when turning. The cost function includes both process and terminal costs (Eq.~\ref{eq: general function2}).  
\begin{equation} \label{eq: general function2}
\mathcal L_2(\mathbf{x},\mathbf{u})=\int_{t=0}^{t_{\text{opt}}} \left( L_{\text{op}}(t)+L_{\text{ln}}(t)+ L_{\text{s}}(t)+ L_{\text{e}}(t) +L_{\text{v}}(t)\right) dt + \Phi_2(\mathbf{x}(t_{\text{opt}}))
\end{equation}
Besides the operation cost,  lane deviation cost and safety cost as in Model 1, Model 2 involves travel time cost $L_{\text{e}}$ (Eq.~\ref{eq: efficiency}) and desired velocity deviation cost $L_{\text{v}}$ (Eq.~\ref{eq: velocity cost}) in the running cost function to better capture the travel efficiency of cyclists, since the terminal time  $t_{\text{opt}}$ is not fixed and must be solved to find the optimal trajectory, which we will describe in the next subsection. \\
\textbf{Travel time cost:} It is composed of a single weight factor that accumulates linearly over time in the computation, representing the cyclist’s travel time cost during the journey.
\begin{equation} \label{eq: efficiency}
L_{\text{e}}(t)=\beta_8 \cdot 1
\end{equation}
\textbf{Desired velocity deviation cost:} It is computed as the squared difference between the actual speed and the desired speed. Here, it is included in the process cost rather than the terminal cost, reflecting the rider’s urgency to reach the target speed throughout the entire riding period.
\begin{equation} \label{eq: velocity cost}
L_{\text{v}}(t)=\beta_9(v(t)) -v_{\text{d}})^2 
\end{equation}
\textbf{Terminal cost:} In turning scenarios, we use soft constraints $\Phi_2(\mathbf{x}(t_{\text{opt}}))$  (Eq.~\ref{eq: terminal cost2}) with a large weight $\beta_9$ to constrain the deviation of the terminal state $\mathbf{x}(t_{\text{opt}})$ from the desired terminal state $\mathbf{x}_{\text{d}}$ (Eq.~\ref{eq: desired terminal state}). We regard the midpoint of entry lane as an approximate target point in this scenario. The soft constraint allows some tolerance regarding both the offset from the actual target point and deviations at the execution level.  
\begin{equation} \label{eq: terminal cost2}
\Phi_2(\mathbf{x}(t_{\text{opt}}))=\beta_{10} ((\theta(t_{\text{opt}}) - \theta_{\text{d}})^2+(x(t_{\text{opt}})-x_{\text{d}})^2+(y(t_{\text{opt}})-y_{\text{d}})^2)
\end{equation}
In deceleration scenarios, Eq.~\ref{eq: desired terminal state} is applied as a hard constraint on the terminal state, reflecting the requirements imposed by traffic regulations.  
\begin{equation} \label{eq: desired terminal state}
\mathbf{x}_{\text{d}}=[x_{\text{d}},y_{\text{d}},v_{\text{d}},\theta_{\text{d}}]
\end{equation}
\begin{equation} \label{eq:  terminal equality constraint}
\mathbf{x}(t_{\text{opt}})=\mathbf{x}_{\text{d}}
\end{equation}
\subsection{Solution}
Due to the non-linearities in the system dynamics, cost function, and constraints, we adopt a direct solution approach to the optimal control problem (see Eq.~\ref{eq: nlp problem}). The continuous-time problem is first transcribed into a finite-dimensional nonlinear program (NLP) by discretising the time horizon into N time steps. At each step $k$, discrete state variables $\mathbf{x}_k$ and control inputs $\mathbf{u}_k$ are introduced, and the continuous-time dynamics are approximated by their discrete-time counterpart. The integral cost is represented as the sum of the process (stage) costs over all time steps, combined with a terminal cost at the final step, while all path and terminal constraints are imposed as algebraic inequality or equality constraints in the NLP. This large-scale nonlinear programming problem is solved using IPOPT (Interior Point Optimiser) solver \citep{wachter2006implementation} under open source framework CasADi \citep{Andersson2019}, a primal–dual interior-point method. It iteratively optimises the problem to find an optimal solution that satisfies the Karush-Kuhn-Tucker (KKT) conditions. 
\begin{subequations}\label{eq: nlp problem}
\begin{align}
\min_{\{\mathbf{x}_k,\mathbf{\mathbf{u}}_k\}_{k=0}^{N}} \quad 
& \mathcal L\;=\; \sum_{k=0}^{N-1} \ell(\mathbf{x}_k,\mathbf{u}_k)\;+\;\Phi(\mathbf{x_N}) \label{eq:nlp_cost}\\[2mm]
\text{s.t.}\quad 
& x_0 = \bar{x}_0, \label{eq:nlp_ic}\\
& x_{k+1} = f_d(\mathbf{x}_k,\mathbf{u}_k;\Delta t), && k=0,\dots,N-1, \label{eq:nlp_dyn}\\
& u_{\text{lb}} \le \mathbf{u}_k \le u_{\text{ub}}, && k=0,\dots,N-1, \label{eq:nlp_ubox}\\
& x_{\text{lb}} \le \mathbf{x}_k \le x_{\text{ub}}, && k=0,\dots,N,   \label{eq:nlp_xbox}\\
& g_{\text{lb}} \le g(\mathbf{x}_k,\mathbf{u}_k) \le g_{\text{ub}}, && k=0,\dots,N-1, \label{eq:nlp_path}\\
& h(x_N)=0. \label{eq:nlp_terminal}
\end{align}
\end{subequations}
$\mathbf{x}_k$ represents the state variables at $k$ step (Eq.~\ref{eq: state variables}) with lower bound $x_{lb}$ and upper bound $x_{ub}$ (Eq.~\ref{eq:nlp_xbox}). Control variables $\mathbf{u}_k$ are limited by lower bound $u_{\text{lb}}$ and upper bound $u_{\text{ub}}$ (Eq.~\ref{eq:nlp_ubox}). $\mathcal L$  (Eq.~\ref{eq: cost function}, Eq.~\ref{eq: general function2}) is the cost to be minimised, which consists of process cost $\ell(\mathbf{x}_k,\mathbf{u}_k)$ and terminal cost $\Phi(\mathbf{x}_N)$ (Eq.~\ref{eq: terminal cost}, Eq.~\ref{eq: terminal cost2}). $g(\mathbf{x}_k,\mathbf{u}_k)$ is used to represent inequality constraints with a lower bound $g_{\text{lb}}$ and an upper bound $g_{\text{ub}}$. By setting  $g_{\text{lb}}$  =$-\infty$ and $g_{\text{ub}}$=$0$, we obtain a “less-than-or-equal-to” constraint. 
In the fix horizon model 1, The control variable $\mathbf{u_{1k}}$ consists of linear acceleration $a_k$, and angular velocity $\omega(t)$:
\begin{equation} \label{eq: control_variables1}
\mathbf{u}_{1k}=\left[a_k, \omega_k\right]^T
\end{equation}  
Time interval between step $k$ to $k+1$ $\Delta t=T/(N-1)$ is consistent in Model 1.
In the fixed target point but flexible terminal time model 2, we introduce t as an auxiliary control variable and use a normalised time variable $\tau\in[0,1]$ so that the actual time is $t=\tau t_{\text{opt}}$. This allows all time-dependent variables to stretch or shrink as $t_{\text{opt}}$ changes. Time interval between step $k$ to $k+1$ is $\Delta t=\tau t_{\text{opt}}/(N-1)$. The control variable $\mathbf{u_{2k}}$ for model 2 is defined as follows:
\begin{equation} \label{eq: control_variables2}
\mathbf{u}_{2k}=\left[a_k, \omega_k,t_{opt}\right]^T
\end{equation}  
$h(x_N)$ serves as terminal equality constraint (Eq.~\ref{eq:  terminal equality constraint}). Apart from this, the initial guess for the control variables is provided for the primal-dual solution. Convergence tolerance is set to $10^{-6}$ to achieve accurate results.
\begin{table}[pos=!tbp]
\centering
\begin{tabular}{p{3cm} p{1cm} p{2cm} p{2cm} p{2cm} p{2cm} p{2cm}}
\hline
Scenario & Model & Decision variables & Constraints & Solver time mean range [s] & Pipeline time mean range [s] & Iteration range \\\hline
Lane keeping & 1 & 160 & 480 & 1.37–1.83 & 2.69–3.11 & 46–83 \\
Abstacle avoidance & 1 & 160 & 480 & 0.57–1.69 & 2.61–4.12 & 19–44 \\
Acceleration & 1 & 100 & 300 & 0.16–0.24 & 0.62–0.70 & 12–22 \\
Traffic light & 1 & 160 & 480 & 2.86–4.48 & 3.96–5.47 & 105–175 \\
Overtaking & 1 & 160 & 560 & 1.35–1.83 & 4.22–4.66 & 16–41 \\
Deceleration & 2 & 101 & 358 & 0.11–0.14 & 0.65–0.65 & 6– 9\\
Turning & 2 & 101 & 350 & 0.23–0.43 & 0.67–0.87 & 15–33 \\\hline
    \caption{Computational load of the optimisation framework across representative cyclist behaviour scenarios. Each parameter case was solved 50 times. Reported values indicate the range of case-level means within each scenario}
    \label{Tab:Computation Table.pdf}
\end{tabular}
\end{table}
The computational load is evaluated for all representative scenarios by solving each parameter case 50 times. The solver time refers to the IPOPT solution time, while the pipeline time includes the full optimisation workflow, including problem construction, parameter preparation, solver execution, and result extraction. Deceleration and turning scenarios with Model 2 generally show low computational cost. Most deceleration cases requir only 0.11–0.14 s of mean solver time. Turning cases remain moderate, with mean solver times of 0.23–0.43. In contrast, traffic-light scenarios with Model 1 are the most demanding, requiring 2.86–4.48 s and up to 175 IPOPT iterations. Lane-keeping with Model 1 also show higher solver times of 1.37–3.11s, while overtaking has relatively long pipeline times of 4.22–4.66 s. This suggests that computational load depends not only on NLP size, but also on scenario-specific nonlinearities and parameter settings. These results indicate that computational load depends not only on the number of decision variables and constraints, but also on scenario-specific nonlinearities and parameter settings. The current implementation is therefore suitable for offline numerical analysis, while real-time use would require further solver tuning and code optimisation.
\FloatBarrier
\section{Numerical experiment design}  \label{Sec: Numerical experiment design}
To verify that the model is able to generate plausible behaviour in typical scenarios and identify the influence of parameters on the resulting cyclist behaviour, we design a series of numerical experiments under a wide range of scenarios (Fig.~\ref{fig:scenarios}) as shown in Table~\ref{Tab:Table.pdf}. 

\begin{table}[pos=!tbp]
    \centering
    \scriptsize

    \begin{tblr}{
        colspec = {
            Q[l]
            Q[l,wd=2cm]
            Q[l,wd=6cm]
            Q[l,wd=1.8cm]
            Q[l,wd=3cm]
        },
        cells = {valign=m},
        colsep = 3pt,
        rowsep = 3pt,
        hlines,
        vlines,
        row{1} = {font=\bfseries},
        cell{2}{1} = {r=2}{m},
        cell{2}{2} = {r=2}{m},
        cell{2}{5} = {r=2}{m},
        cell{4}{1} = {r=4}{m},
        cell{5}{2} = {r=3}{m},
        cell{5}{5} = {r=3}{m},
        cell{8}{1} = {r=3}{m},
        cell{8}{2} = {r=3}{m},
        cell{8}{5} = {r=3}{m},
        cell{11}{1} = {r=2}{m},
        cell{11}{2} = {r=2}{m},
        cell{11}{5} = {r=2}{m},
    }

    Index
    & Scenario
    & Goal
    & Independent Parameter
    & Mathematical Model \\

    1
    & Lane-keeping and stationary obstacle avoidance
    & Explore how cyclists' different rule compliance (lane-keeping) influences the trajectory
    & $\beta_5$
    & Model 1 \\

    &
    & Study how the trade-off between rule-violation penalties, safety cost and operational cost shapes trajectories in the stationary obstacle-avoidance scenario
    & $\beta_5$
    & \\

    2
    & Acceleration
    & Investigate how the cyclists' different penalty cost on acceleration discomfort influences the speed in the acceleration process
    & $\beta_2$
    & Model 1 \\

    & Deceleration
    & Analyse how the cyclists' different penalty cost on deceleration discomfort influences the speed
    & $\beta_1$
    & Model 2 \\

    &
    & Examine how cyclists' proximity to the desired speed throughout the deceleration process influences the speed
    & $\beta_9$
    & \\

    &
    & Verify how the cyclists' different levels of urgency to stop influence the speed
    & $\beta_8$
    & \\

    3
    & Turning
    & Study the changes in cycling speed along the trajectory under different turning radius
    & $x_{\text{d}}$, $y_{\text{d}}$
    & Model 2 \\

    &
    & Investigate the changes in cycling speed along the trajectory under different initial speeds in the turning scenario
    & $v_0$
    & \\

    &
    & Verify how cyclists' different penalty cost on turning discomfort influences the path on curve
    & $\beta_3$
    & \\

    4
    & Traffic light
    & Analyse the impact of the remaining red traffic light time on cyclists' speed change pattern
    & $\Delta(t)$
    & Model 1 \\

    &
    & Study the impact of red traffic light resistance on cyclists' speed change pattern
    & $\beta_4$
    & \\

    5
    & Overtaking / following
    & Verify how the overtaken cyclist with different speeds influence the overtaking cyclist trajectory
    & $v_{obs}$
    & Model 1 \\

    \end{tblr}

    \caption{Experimental design in different scenarios}
    \label{Tab:Table.pdf}
\end{table}
\subsection{Scenario 1: lane keeping and static obstacle avoidance}
The goal of the first experiments in this scenario is to investigate how cyclists' diverse rule compliance ($\beta_5$) (tendencies to return to the desired lane position) affects the modelled trajectory over a fixed horizon with model 1. At this point, we simulate a one-way lane with a width of 1.5 m, assuming that the cyclist aims to stay as close to the centre of the lane as possible and tries not to ride across the boundary based on Eq.~\ref{eq: lane cost}. An initial lateral offset of 2 meters from the lane centre is set to observe the modelled trajectories as they return to the lane centre. Additionally, the initial speed is set as the desired speed of 4m/s.

In the second experiment, we test how the model balances lane-keeping and obstacle avoidance behaviours. The initial speed and the desired speed at the terminal time are set to the same value with 4m/s.  We initialise the cyclist with a 0.6 m lateral offset near the bicycle-lane boundary with $y=\pm 0.75 m$. Two circular obstacles are placed at (5, 0.3) with radius 0.3 m and at (10, -0.4) with radius 0.5 m. We adjust the rule violation cost weight ($\beta_5$) to model the trajectory, governing whether cyclists cross lane boundaries when balancing safety and operation cost in the obstacle avoidance scenario. 
\subsection{Scenario 2: acceleration and deceleration scenarios}
We aim to study the acceleration and deceleration processes of cycling. 
The goal of the acceleration experiment in this scenario is to simulate the acceleration process along a straight lane over a fixed horizon, with varying values of the acceleration-related cost weight  $\beta_2$. The cyclist is expected to accelerate from 0 to a desired speed of 4 m/s.  The cost associated with speed deviation is maintained throughout the entire process, ensuring that the actual acceleration process remains unaffected by the simulation horizon. 

Apart from this, three deceleration experiments are designed to explore how proximity to the desired speed ($\beta_9$) throughout the process, how the cyclists' different levels of urgency to stop  ($\beta_8$) and how the cyclists’ different penalty weight on deceleration discomfort  ($\beta_1$) influence the deceleration process. The deceleration process is simulated using model 2. Terminal state is constrained by equality Eq.~\ref{eq:  terminal equality constraint}. Eq.~\ref{eq: general function2} is utilised as a cost function in this experiment to simulate the deceleration cost with the requirement to stop at a fixed spatial position with initial speed 4m/s (e.g.\ a stop demand facing a red light or a stop traffic sign). 
\subsection{Scenario 3: turning scenarios}
To investigate cyclists' behaviour during turns, we utilise the centre point of the turning lane as the terminal target point in model 2 with fix target. Soft constraints limit terminal states (Eq.~\ref{eq: terminal cost2}).  We set $\beta_9=0$ to remove the desired-velocity deviation penalty and observe the speed profile during turning with an initial speed $4m/s$. We set maximum centripetal acceleration (dry) to highlight the change of velocity and angular velocity under different radii 1m and 7m. At first, we explore the changes in cycling speed along the trajectory under different turning radii. The initial state, terminal desired heading and cost weights are constant. After that, an experiment is designed to investigate the changes in cycling speed along the trajectory under different initial speeds $v_0$. Furthermore, how cyclists’ different penalty cost on turning discomfort $\beta_3$ influence the path on curve, are examined. 
\subsection{Scenario 4: traffic light scenarios}
In the traffic light scenario, we configure the traffic light switch from red to green, to simulate how cyclists make their decisions on acceleration and deceleration patterns. Since there is no explicit target point in this process, we apply Model 1 over a fixed 8-second horizon. The initial velocity is set at 4 m/s. We assume the cyclist is aware of the complete change plan of the traffic light over the planning horizon given by the cycling assistant system. Experiments are designed to explore the impact of the remaining red light time $\Delta(t)$ (Eq.~\ref{eq: sk function}) and the impending effect of red lights $\beta_4$ on speed patterns of cyclists. It is assumed that the cyclist begins at the centreline of the bicycle lane and continues to travel straight along this centreline throughout the scenario. Lateral movement is not considered in these scenarios as well.
\subsection{Scenario 5: overtaking/following scenarios}
In this scenario, we assume that visible dynamic obstacles move at a constant velocity, and the position of the obstacle can be predicted at every timestamp. We limit deviations from the desired speed in the terminal cost, providing cyclists with the flexibility to plan their motion tactically and operationally. Model 1 with fixed horizons are utilised to remove the spatial limit for the overtaking or following process. We investigate how cyclists make tactical decisions and model the speed trajectories generated when facing obstacles at different speeds. 
\FloatBarrier
\section{Simulation results}  \label{Sec: Simulation Results}
\subsection{Lane keeping and static obstacle avoidance}
We analyse how cyclists with varying levels of rule compliance (lane keeping) affect the modelled trajectory over a fixed horizon in the initial-position-deviation and obstacle-avoidance situations.

\begin{figure}[pos=!tbp]
  \centering
  \includegraphics[width=0.8\textwidth]{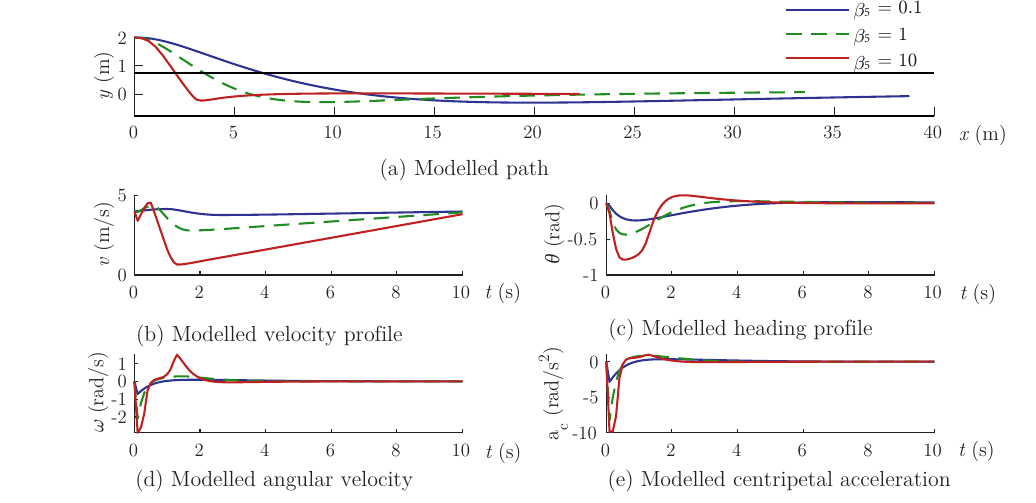}
  \caption{Optimal results from the cyclist's perspective for \textbf{lane-keeping scenario} with cyclists' diverse tendencies to return to the desired lane position,$\beta_5$ = 0.1, 1 and 10 }\label{fig:f1_1}
\end{figure}

Fig.~\ref{fig:f1_1} presents three simulated trajectories that originate from the same initial position with a lateral offset to the lane centre, under different $\beta_5$. As we can see from Fig.~\ref{fig:f1_1}a, \ref{fig:f1_1}c, and \ref{fig:f1_1}d, all three trajectories move towards the lane centre and reach the desired terminal velocity and heading. As $\beta_5$ in Eq.~\ref{eq: lane cost} increases, the penalty on the lane deviation is larger, the model produces more aggressive re-centring trajectories that turn sharply toward the lane centre, at the expense of a larger centripetal acceleration cost (Fig.~\ref{fig:f1_1}e). The model chooses to reduce the velocity in order to balance the centripetal acceleration cost (Fig.~\ref{fig:f1_1}b). This, however, may result in a terminal cost due to deviation from the desired speed. As the bicycle approaches the lane centre, the lane deviation cost and the centripetal acceleration cost decrease, and the terminal cost term dominates the model behaviour and drives the bicycle to accelerate towards the desired speed. 

\begin{figure}[pos=!tbp]
  \center
  \includegraphics[width=0.8\textwidth]{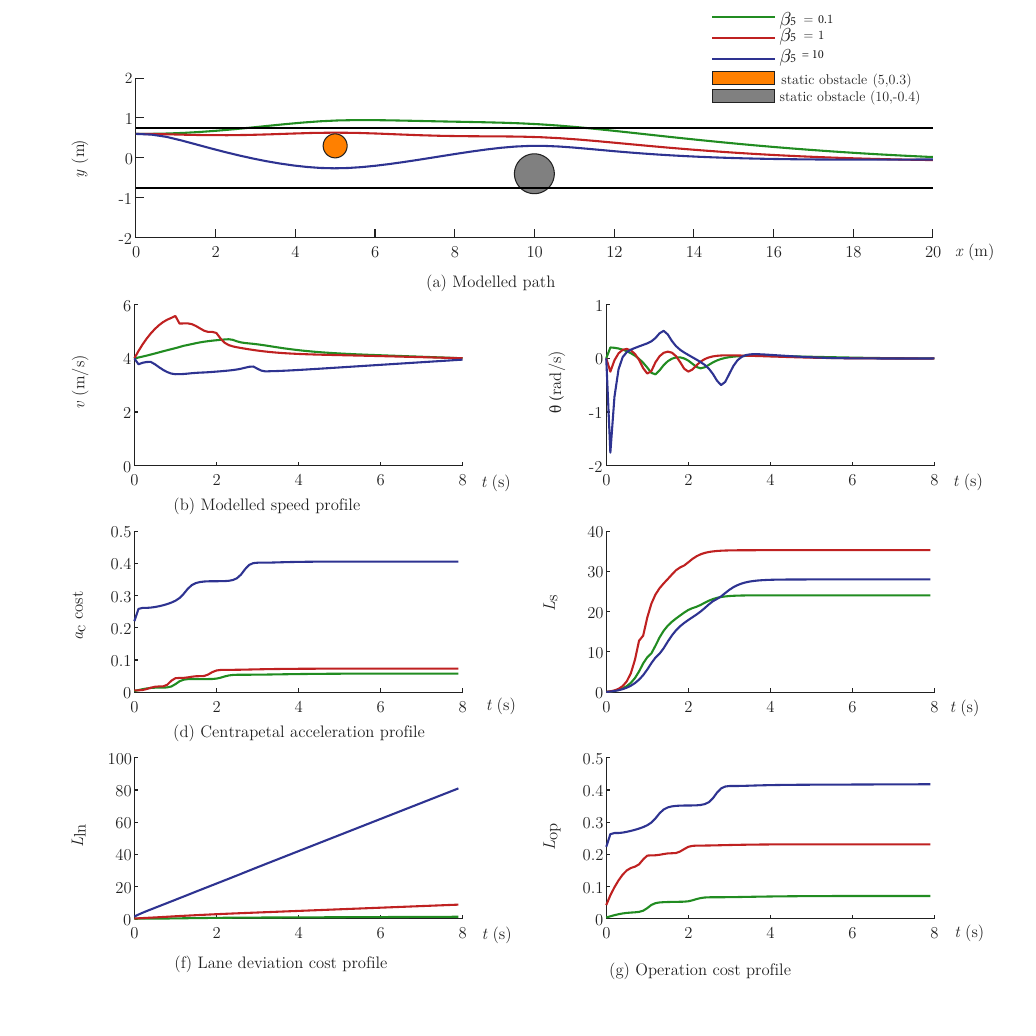}
  \caption{Optimal results from the cyclist's perspective for \textbf{stationary obstacle avoidance scenarios} with varying capacities of cyclists to tolerate rule violations, $\beta_5$ = from 0.1, 1 and 10}\label{fig:4_5.pdf}
\end{figure}

In Fig.~\ref{fig:4_5.pdf}, we show how the trade-off among lane deviation costs, safety costs, and operational costs shapes the trajectories in obstacle-avoidance scenarios. When the lane deviation cost outweighs safety cost (e.g., the red curve with larger $\beta_5$ vs. the green curve), the trajectory remains more rule-compliant despite tighter safety margins (Fig.~\ref{fig:4_5.pdf}e). Furthermore, when the weight on the lane deviation cost further increases, it dominates the resulting trajectory (e.g., blue curve with the largest $\beta_5$), and the model favours rule-compliant results even if the trajectory requires higher operational cost (Fig.~\ref{fig:4_5.pdf}g). These cost weight settings yield distinct avoidance patterns in an obstacle-avoidance scene.
\subsection{Acceleration and deceleration}
\begin{figure}[pos=!tbp]
  \centering
  \includegraphics[width=0.8\textwidth]{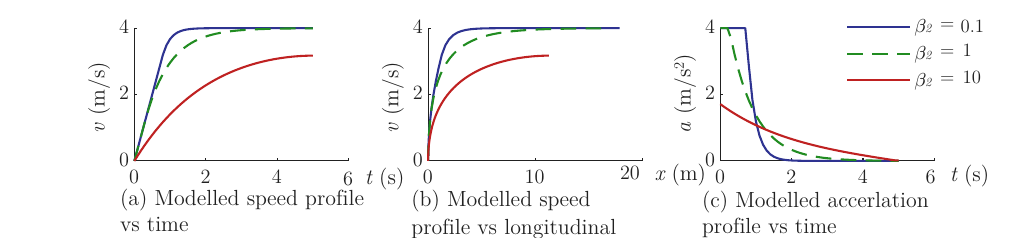}
  \caption{Optimal results from the cyclist's perspective for \textbf{acceleration scenario} over horizon 5s with cyclists' different penalty cost on acceleration discomfort, $\beta_2$ = 0.1, 1 and10 }\label{fig:1_3_1}
\end{figure}

\begin{figure}[pos=!tbp]
  \centering
  \includegraphics[width=0.8\textwidth]{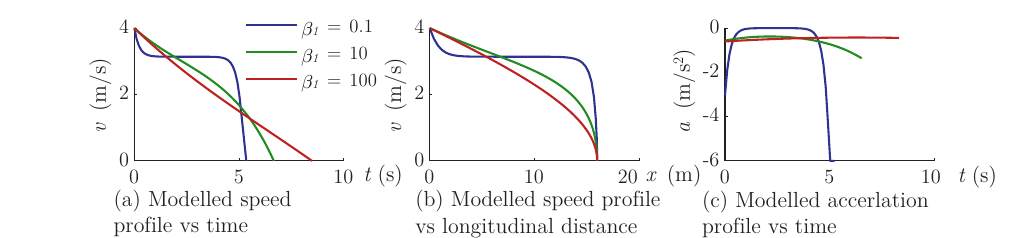}
  \caption{Optimal results from the cyclist's perspective for \textbf{deceleration scenario} approaching to a stop line 16 m ahead with cyclists’ different penalty cost on deceleration discomfort, $\beta_1$ = 0.1, 10 and 100 }\label{fig:1_4_1}
\end{figure}

\begin{figure}[pos=!tbp]
  \centering
  \includegraphics[width=0.8\textwidth]{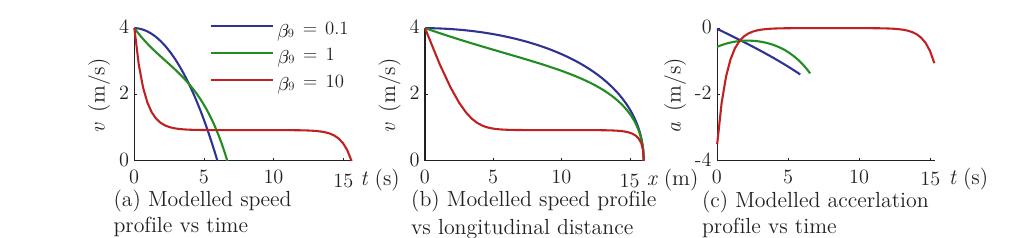}
  \caption{Optimal results from the cyclist's perspective for \textbf{deceleration scenario} approaching to a stop line 16 m with cyclists’ various proximity to the desired speed, $\beta_9$ = 0.1, 1 and 10}\label{fig:1_4_2}
\end{figure}

\begin{figure}[pos=!tbp]
  \centering
  \includegraphics[width=0.8\textwidth]{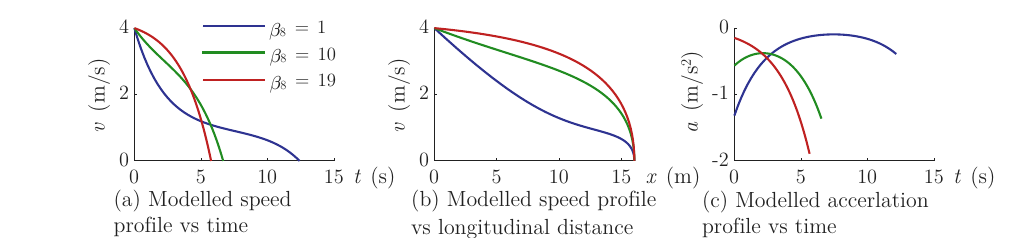}
  \caption{Optimal results from the cyclist's perspective for \textbf{deceleration scenario} approaching to a stop line 16 m with cyclists’ different cost weight on travel time , $\beta_8$ =  1, 10 and 19}\label{fig:1_4_3}
\end{figure}

In the acceleration scenario, Fig.~\ref{fig:1_3_1} illustrates the three cyclist speed and acceleration profiles under different weights of acceleration cost. As $\beta_2$ in Eq.~\ref{eq: operation cost} increases, the operational cost of acceleration becomes higher. Consequently, the time required to accelerate from zero to the desired speed increases. When $\beta_2$ becomes excessively large, such as $\beta_2=10$ (red curve), the cyclist fails to reach the desired speed within the prediction horizon. \\
In the deceleration scenarios,  $\beta_1$ represents the weight of the deceleration operation cost. Different $\beta_1$ leads to two deceleration patterns: when $\beta_1$ reaches 100, the result shows uniform and small deceleration with the red curve in Fig.~\ref{fig:1_4_1}; with smaller $\beta_1$ values, the model exhibits a slight deceleration and keeps speed until it is close to the stop line. It then decelerates abruptly. This reflects cyclists with a higher tolerance for braking discomfort. The deceleration phase is shorter since the average speed is higher compared to the speed of other cyclists with various $\beta_1$.\\
Apart from this, we use parameter $\beta_9$ from Eq.~\ref{eq: velocity cost} to simulate the cost of deviation from desired speed ($v_d=0$),  which can also be interpreted as the effort to maintain the bicycle's speed during deceleration. It is defined as the square of the current velocity in this scenario and corresponds to the work done to overcome resistance (e.g., aerodynamic drag). Larger $\beta_9$ represents the cyclists who prefer to overcome less resistance; they initially decelerate significantly, quickly reaching a speed close to the desired value, and then proceed slowly toward the stop line (red curve in Fig.~\ref{fig:1_4_2}).\\
Fig.~\ref{fig:1_4_3} shows the deceleration profiles for cyclists with different $\beta_8$ (Eq.~\ref{eq: efficiency}), demonstrating how the travel-time cost term affects the model behaviour with terminal constraints. $\beta_8$ can be interpreted as cyclist's different levels of urgency to stop. Two deceleration patterns are shown: larger $\beta_8$ for cyclists with lower efficiency requirements (green and red curves) and smaller $\beta_8$(blue curve) for cyclists who are in urgent need to stop.

\subsection{Turning}
\begin{figure}[pos=!tbp]
  \centering
  \includegraphics[width=0.8\textwidth]{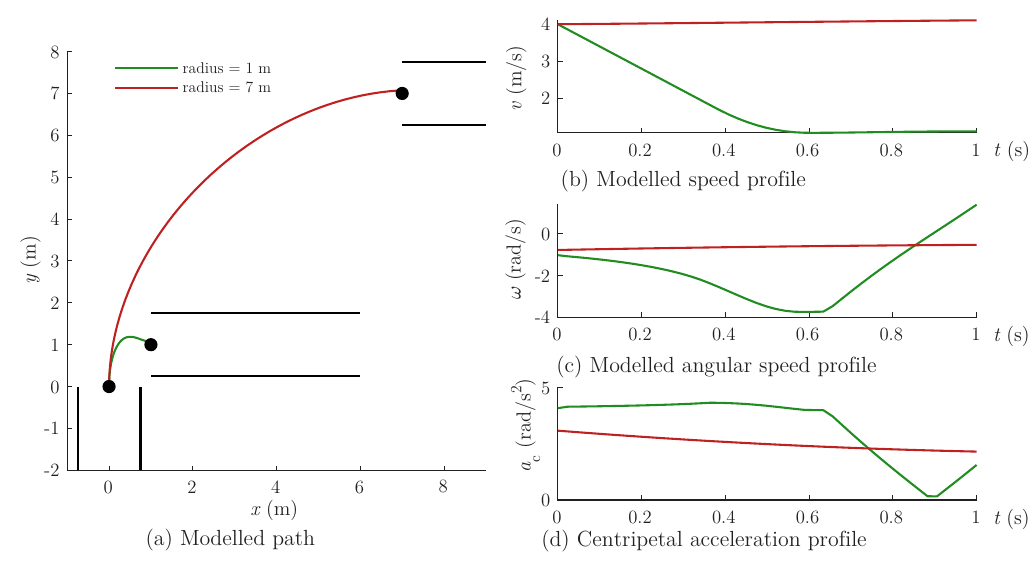}
  \caption{Optimal trajectory results for \textbf{turning scenarios} with different turning radius} \label{fig: 2_1_1.pdf}
\end{figure}

In these scenarios, turning behaviours have been simulated using a fixed-target model. Fig.~\ref{fig: 2_1_1.pdf} first shows the modelled trajectories of a cyclist from A (0,0) to different fixed target points of B (1,1) with a smaller radius (green curve) and of C (7,7) with a larger radius (red curve). For a larger turning radius, the optimal velocity from the cyclist's perspective does not decrease due to the unsaturation of centripetal acceleration. For a smaller turning radius, both cycling speed decreases as angular velocity increases until approximately $0.6s$ due to centripetal acceleration-related cost.

\begin{figure}[pos=!tbp]
  \centering
  
  \includegraphics[width=0.8\textwidth]{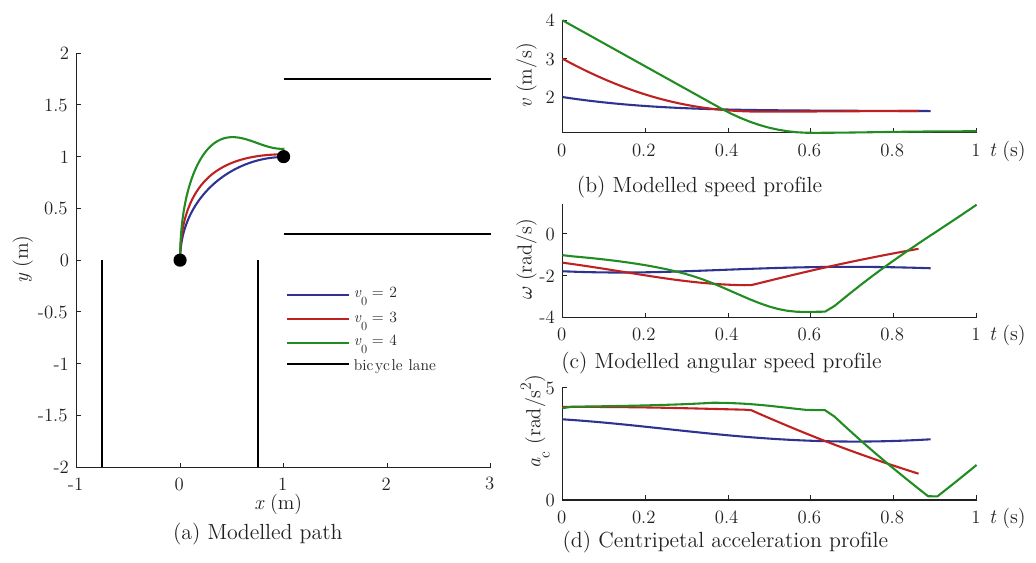}
  \caption{Optimal trajectory results for \textbf{turning scenarios} with different initial speed $v_0$}\label{fig: 2_1_3.pdf}
\end{figure}

Apart from this,  we explored how the trajectory is affected under different initial speeds in turning with a small radius (Fig.~\ref{fig: 2_1_3.pdf}). With a high initial speed with $4m/s$ (green curve) on a small turning radius, the optimiser first drives centripetal acceleration to the upper limit with increasing $\omega$, accompanied by a speed reduction until the sharp turn around $0.65s$. After that, centripetal acceleration decreases toward zero as $\omega$ is near 0 at around $0.9s$. To satisfy the terminal position within the entry lane, $\omega$ then reverses the sign, when the cyclist maintains a low speed in the final stage of the turning process. By contrast, a lower initial speed yields an optimised path with flatter curvature, no reversal and stable speed (blue curve).  

\begin{figure}[pos=!tbp]
  \centering
  \includegraphics[width=0.8\textwidth]{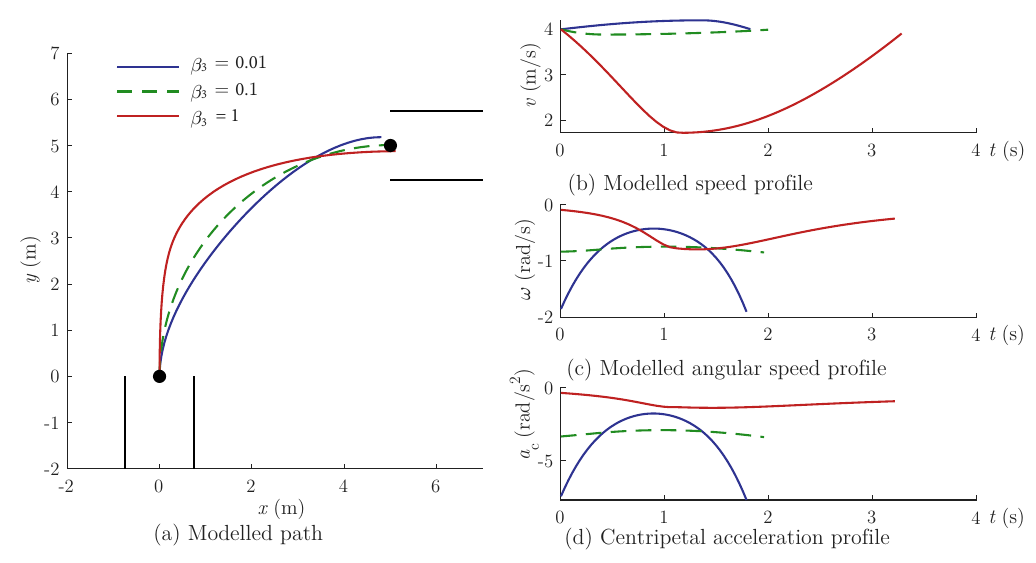}
  \caption{Trajectory result for \textbf{turning scenarios} with cyclists’ different penalty cost on
turning discomfort, $\beta_3$ = from 0.01, 0.1 and 1}\label{fig: 2_4.pdf}
\end{figure}

Another experiment aims to explore how cyclists with different centripetal acceleration cost weights influence their paths on curves from A(0,0) to D(5,5), as shown in Fig.~\ref{fig: 2_4.pdf}. Small $\beta_3$ with 0.01 (blue curve) leads to a slight increase of the initial speed during flatter curvature in the middle (Fig.~\ref{fig: 2_4.pdf}b). It represents cyclists who can tolerate discomfort well from centripetal forces and operate near the centripetal limit at the beginning and end of the turning (blue curve in Fig.~\ref{fig: 2_4.pdf}c). With a larger penalty on centripetal acceleration, cyclists slow down in tight curves until around $1.2s$ and accelerate in flat curves afterwards (red curve in Fig.~\ref{fig: 2_4.pdf}b), the centripetal acceleration remains at a relatively small value (red curve in Fig.~\ref{fig: 2_4.pdf}d).
\subsection{Traffic light}
\begin{figure}[pos=!tbp]
  \centering
  \includegraphics[width=0.8\textwidth]{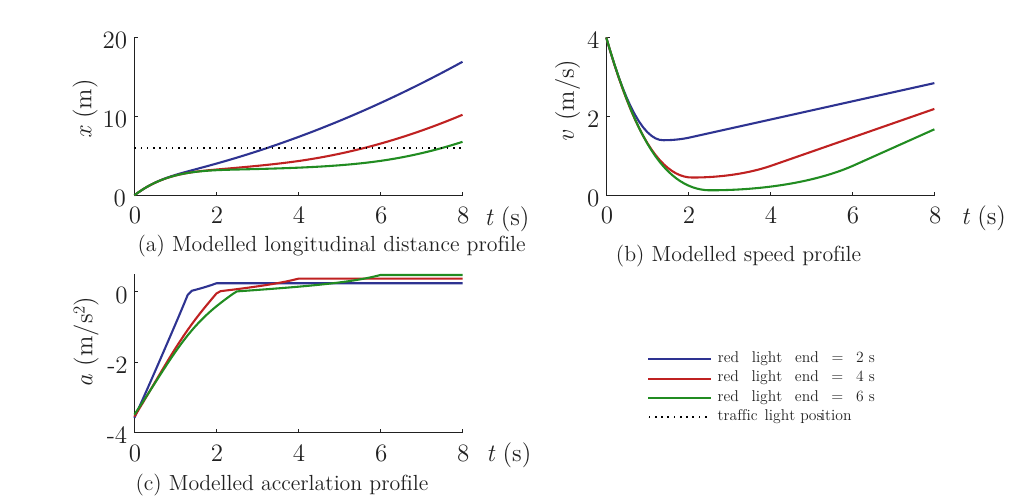}
  \caption{Optimal results from the cyclist's perspective for \textbf{traffic light scenarios} with different end time of red
traffic light}\label{fig: 3_1.pdf}
\end{figure}

In this section, we analyse the impact of red-light timing and red-light resistance on cyclists' speed-change patterns in the red-to-green scenario.
Fig.~\ref{fig: 3_1.pdf} illustrates the effect of red-light end times at 2, 4, and 6 s on the modelled trajectory within an 8 s horizon. Longer red phases lead to greater speed reductions from the initial speed due to the longer effect of the resistance cost term (Eq.~\ref{eq: safety equation}). A consistent pattern is that cyclists initiate acceleration \textbf{prior} to the red’s termination. The later the red light ends, the deeper the speed drops due to a longer deceleration process, and the earlier cyclists initiate pre-acceleration so that they reach the desired speed sooner. 

\begin{figure}[pos=!tbp]
  \centering
  \includegraphics[width=0.8\textwidth]{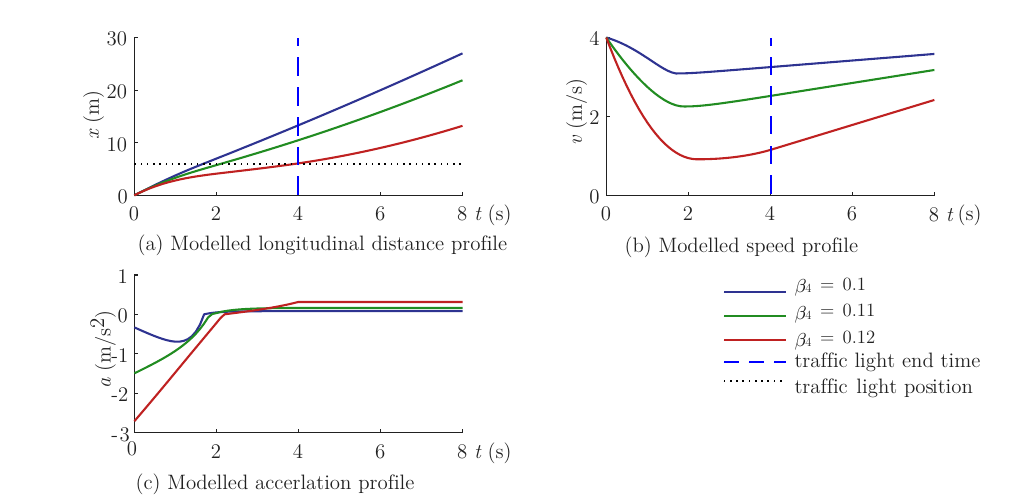}
  \caption{Optimal results from the cyclist's perspective result for \textbf{traffic light scenarios} with different red traffic light resistance perceived by cyclists, $\beta_4$ = 0.1, 0.11 and 0.12}\label{fig: 3_2.pdf}
\end{figure}

Additionally the effect of varying weights of resistance force term in cost function ($\beta_4$) on the modelled trajectory is shown in Fig.~\ref{fig: 3_2.pdf}, which indicates different levels of concern of cyclists for red lights. Cyclists with greater concern (larger $\beta_4$) about the red light (red curve) decelerate to lower speeds because of the large resistance and initiate acceleration later than less concerned cyclists. 
\subsection{Overtaking/following}
\begin{figure}[pos=!tbp]
  \centering
  \includegraphics[width=0.8\textwidth]{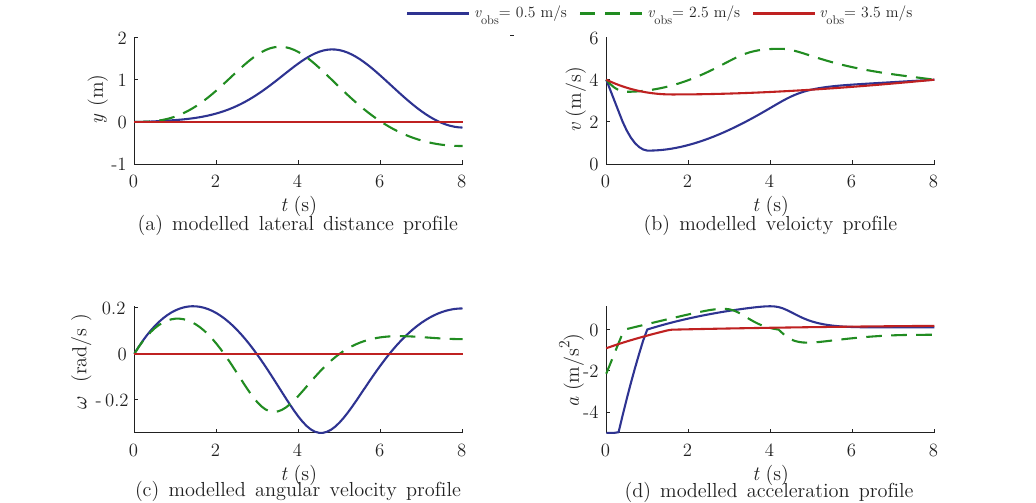}
  \caption{Optimal results from the cyclist's perspective for \textbf{overtaking scenarios} with various speed of overtaken $v_{\text{obs}}$\label{fig:5_1_2.pdf}}
\end{figure}

\begin{figure}[pos=!tbp]
  \centering
  \includegraphics[width=0.8\textwidth]{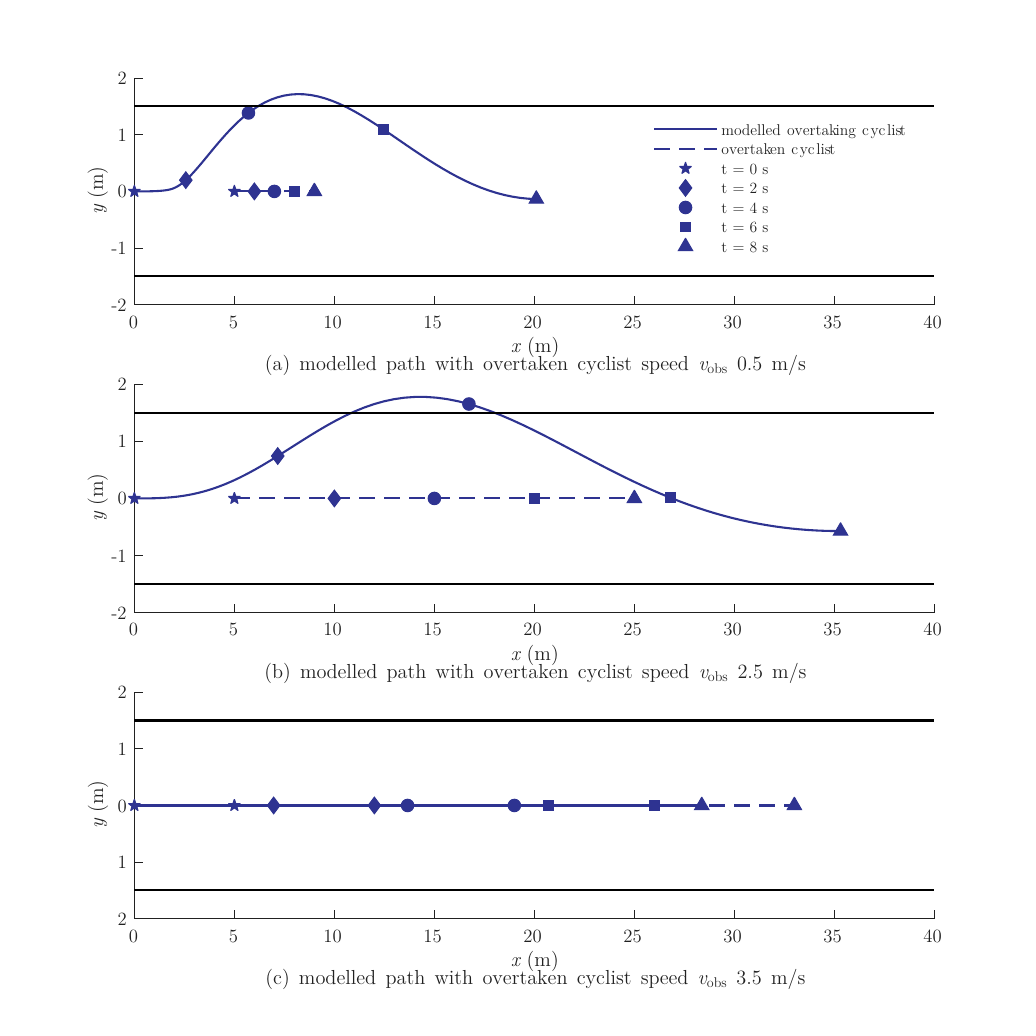}
  \caption{Modelled path results for an \textbf{overtaking/following scenario} with various speed of overtaken $v_{\text{obs}}$. Markers indicate the cyclist’s position at different time instances., solid curve represents the overtaking cyclist's path, dashed line represents the overtaken cyclist's path. Lane boundaries are presented with black solid lines at $y$=1.5 and $y$=-1.5.\label{fig:5_1_1.pdf}}
\end{figure}

This scenario investigates how an overtaking cyclist makes tactical decisions and plans a trajectory when encountering obstacles with different speeds. The obstacle is represented by rhombuses to approximate near-field safety costs in dynamic interactions (Fig.~\ref{fig:diamond.pdf}). 
The obstacle moves at speeds between 0.5 m/s and 3.5 m/s. The cyclist’s initial and desired target speeds at the end of the horizon are both set to 4 m/s, which is higher than the overtaken cyclist's speed, motivating the overtaking manoeuvre. When speeds are close (e.g., overtaken cyclists at 3.5 m/s), the cyclist abandons the attempt to overtake and remains in the lane (purple curve). For very slow obstacles with 0.5 m/s, the cyclist overtakes at a reduced speed and accelerates to 4 m/s after returning to the lane (solid blue curve). For moderately fast obstacles with 2.5 m/s, the cyclist temporarily increases speed above 4 m/s during overtaking (solid red curve). These results demonstrate distinct velocity adjustment patterns depending on the obstacle’s speed (Fig.~\ref{fig:5_1_1.pdf}). The overtaking trajectories consistently occur on the left-hand side due to the positive initial guess for the angular velocity. The lateral overtaking distance (Fig.~\ref{fig:5_1_2.pdf}a) is influenced by the safety cost (Eq. \ref{eq: safety equation}).
\FloatBarrier
\section{Calibration and validation } \label{Sec: Calibration}
This section presents a calibration and validation effort for the proposed model. Due to the limited availability of detailed, high-quality cycling behaviour data, we scope the effort to examine whether the proposed cyclist behaviour model can reproduce different deceleration-to-stop patterns, given known observed initial and final states. We compare a global calibration with two cluster-based calibration methods and validate the model accordingly. We first present the overall workflow, followed by the clustering method, the calibration optimisation approach, data preparation, and results. 

\subsection{Workflow overview}
\begin{figure}[pos=!tbp]
  \centering
  \includegraphics[width=0.8\textwidth]{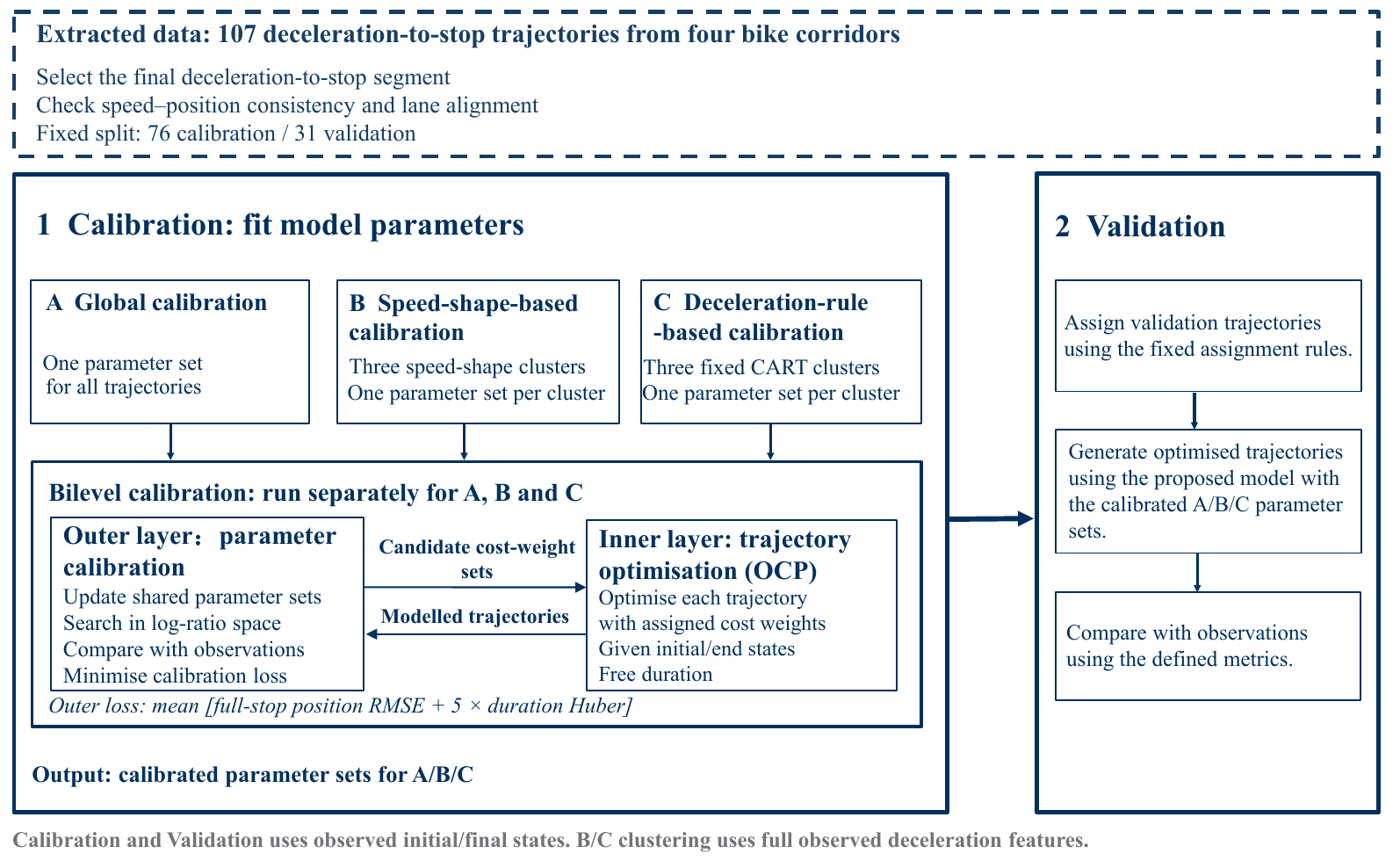}
  \caption{Calibration and evaluation framework for the cyclist behaviour model.}\label{fig:Calibration_Validation_Framework.pdf}
\end{figure}

Figure~\ref{fig:Calibration_Validation_Framework.pdf} summarises the calibration and validation workflow. 
Global calibration method (A) fixes one parameter set for all trajectories, whereas cluster-based calibration (B and C) determines one parameter set per cluster. Speed-shape-based calibration (B) groups trajectories by normalised speed shape, while Deceleration-rule-based calibration (C) uses a fixed assignment rule learned from a trial-calibration test. A bi-level optimisation fitting procedure combines an outer search for model parameters with our proposed inner optimal control model for cycling behaviour. We then apply the frozen parameter set and assignment rules to the validation data to assess how well the calibrated models reproduce other observed deceleration-to-stop trajectories.
\subsection{Clustering method}
Speed-shape-based calibration (B) and deceleration-rule-based calibration (C) both use one parameter set per group, but they form the groups differently. In \textbf{speed-shape-based calibration (B)}, the observed speed $v_{o,i}(t)$ of trajectory $i$ is sampled at 50 equally spaced fractions $\tau_k$ of its duration $T_{o,i}$. Each feature $f_{ik}$ is the speed at sampling point $k$ divided by the initial speed $v_{o,i}(0)$:
\begin{equation}
    f_{ik} =
    \frac{v_{o,i}(\tau_k T_{o,i})}{v_{o,i}(0)},
    \qquad
    \tau_k=\frac{k-1}{49},
    \quad k=1,\ldots,50.
    \label{eq:speed_shape_features}
\end{equation}
Repeating the clustering with 25 or 100 points per profile gives the same group assignments for all 76 calibration trajectories. After standardising these 50 speed features across the trajectories, we use \textit{k}-means to group profiles by their squared distances to the group centroids, this also gives a simple assignment rule. K = 3 gives the highest silhouette score in this feature space (0.310, compared with 0.283 for K = 2 and 0.282 for K = 4). 

In \textbf{deceleration-rule-based calibration (C)}, 
we evaluate candidate parameter sets from feasible ranges on the calibration trajectories. We then compare combinations of three parameter sets using each trajectory’s lowest successful loss, ranking combinations first by failure count and then by mean loss over successful trajectories. After that, we use these group labels to train a shallow CART classifier \citep{breiman1984classification,bertsimas2021interpretable} on five features derived from the observed speed profiles, which are initial speed \(v_0\), observed duration \(T_o\), mean deceleration magnitude \(b=(v_0-v_{\mathrm{end}})/T_o\), half-speed-drop time fraction, and midpoint speed ratio \( \eta = v(T_o/2)/v_0\) obtained by piecewise cubic Hermite interpolation (PCHIP). CART chooses thresholds that reduce the mixture of labels within each resulting group. To keep the assignment rule simple, we limit the decision tree to a maximum depth of two and require at least six calibration trajectories per leaf. The split rules use mean deceleration and the midpoint speed ratio. Let $b_i$ denote the observed mean deceleration in $\mathrm{m/s^2}$ and $\eta_i$ the midpoint speed ratio. The retained assignment rule is
\begin{equation}
    \widehat{c}_i =
    \begin{cases}
        0, & b_i \leq b_{\mathrm{low}}, \\[2pt]
        2, & b_i > b_{\mathrm{high}}
             \ \text{and}\ \eta_i > \eta_{\mathrm{th}}, \\[2pt]
        1, & \text{otherwise},
    \end{cases}
    \label{eq:loss_group_rule}
\end{equation}
where $b_{\mathrm{low}} \approx 0.2886\,\mathrm{m/s^2}$, $b_{\mathrm{high}} \approx 0.4558\,\mathrm{m/s^2}$ and $\eta_{\mathrm{th}} \approx 0.5623$. 
\begin{figure}[pos=!tbp]
    \centering
    \includegraphics[width=0.8\linewidth]{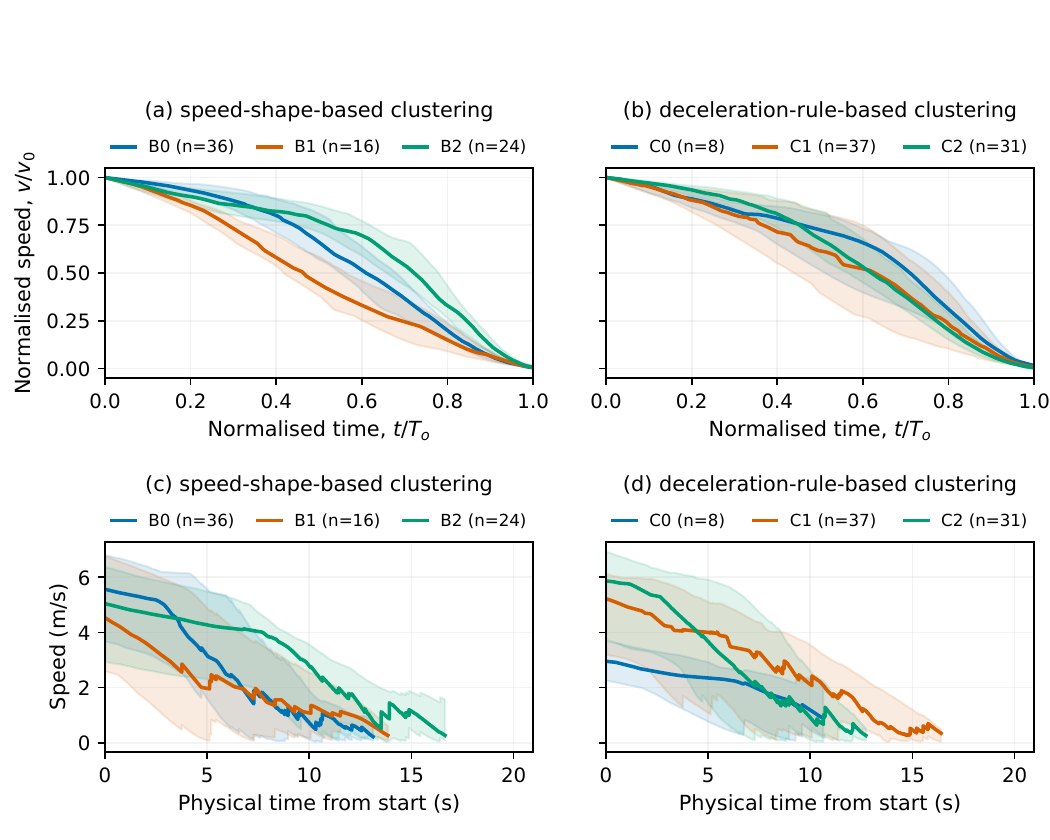}
    \caption{Clustering result of 76 calibration trajectories. Panels (a, c) show speed-shape-based clustering, and panels (b, d) show deceleration-rule-based clustering. In the upper panels, each observed and simulated profile is normalised by its own duration and initial speed. The lower panels retain physical time and speed. Shaded bands show the pointwise 10th--90th percentiles within each group, not confidence intervals.}
    \label{fig:group_speed}
\end{figure}

As a result of clustering, the assigned groups B0, B1 and B2 by \textbf{speed-shape-based calibration (B)} contain 36, 16, and 24 trajectories, respectively. B1 loses more of its initial speed in the first half of the interval, whereas B2 retains a higher relative speed until later (Fig.~\ref{fig:group_speed}a). B0 is generally between them. The silhouette score of 0.310 suggests that the groups are modestly separated in the standardised speed-shape space. 

The rule of \textbf{deceleration-rule-based calibration (C)} assigns 8, 37 and 31 trajectories to the three groups C0, C1 and C2. 
While the three groups show considerable overlap in their normalised speed profiles (Fig.~\ref{fig:group_speed}b), the differences are clearer when speed and time are plotted in physical units (Fig.~\ref{fig:group_speed}d). C0 has a lower median initial speed than C1 and C2, while the median speed declines faster in C2 than in C1. The faster decline in C2 is consistent with its assignment rule, which requires a mean deceleration above $b_{high}$.  In the physical-time panels (Fig.~\ref{fig:group_speed}c, d), trajectories no longer contribute to the model performance after full stop. This changes the sample size in the physical time coordinate and can cause jump in median speed, e.g. speed of B2 near 7.5 s in panel (c). These steps do not imply that individual cyclists accelerated. Group medians and percentile bands are shown only while at least five trajectories remain, so some curves end before reaching zero speed.

\subsection{Bi-level optimisation-based calibration method}
We calibrate the cost weights in Eq.~\ref{eq: general function2} using a bi-level framework. For a given set of weights, the inner layer solves the optimal control problem with Model~2 (Section~\ref{subsec:PlanningwithFixedTarget}). The observed position, heading and speed are utilised as initial and end states during modelling. The deceleration duration is left free and is determined as part of the optimal control problem solution. The outer layer compares the modelled trajectories with the observations and searches for the weights that minimise the calibration loss. We fix $\beta_1=1$ as a reference and calibrate the five ratios $r_j=\beta_j/\beta_1$ for $j=2,3,5,8,9$. We search on a log scale so that equal multiplicative changes in a ratio correspond to equal steps. We then rescale each bounded log interval to $[0,1]$:
\begin{equation}
z_j =
\frac{\log r_j-\log r_j^{\min}}
{\log r_j^{\max}-\log r_j^{\min}}
\in [0,1],
\qquad j=2,3,5,8,9.
\label{eq}
\end{equation}
The lower $r_j^{\min}$ and upper bounds  $r_j^{\max}$ are $1/300,000$ and $10$ for all five ratios. Before each inner loop problem, we convert the search variables $z_j$ back to the cost-weight ratios $r_j$. Evaluating a candidate parameter set requires solving the inner OCP for every trajectory that shares it. We therefore use MATLAB’s \verb|surrogateopt| \citep{mathworks_surrogateopt} in the outer layer, which builds a radial basis function approximation from the evaluated candidates and uses it to choose where to evaluate next, balancing low estimated loss with exploration of less sampled regions. During calibration, we use a fixed random seed and allow up to 60 candidate evaluations per parameter set.

The calibration loss in the outer layer is described in Eq.~\ref{eq:calibration_loss}, including the position RMSE and a weighted timing penalty.  The position term compares the two trajectories at the same physical time until both have stopped, holding each at its own final position after it ends. When a cyclist moves slowly near a stop, the two positions can remain close even when the stopping times differ. The timing term penalises this difference directly by applying the scaled Huber function. $T_{p,i}$ and $T_{o,i}$ are the simulated and observed stopping times, respectively, and $H_{\delta}$ is the scaled Huber loss.
 
\begin{equation}
\begin{aligned}
L &=
\frac{1}{N}\sum_{i=1}^{N}
\left[
    \sqrt{
        \frac{1}{T_{o,i}}
        \int_{0}^{\max\{T_{p,i},T_{o,i}\}}
        \bigl\|\bar{\mathbf{p}}_{p,i}(t)
              -\bar{\mathbf{p}}_{o,i}(t)\bigr\|_2^2
        \,\mathrm{d}t
    }
    + 5\,H_{\delta}\!\left(\log\frac{T_{p,i}}{T_{o,i}}\right)
\right],\\
\delta &= \log(1.25).
\end{aligned}
\label{eq:calibration_loss}
\end{equation}
where the scaled Huber function \citep{huber1964robust} is defined as
\begin{equation}
    H_{\delta}(e) =
    \begin{cases}
        \dfrac{e^2}{2\delta},
        & |e| \leq \delta, \\[6pt]
        |e|-\dfrac{\delta}{2},
        & |e| > \delta.
    \end{cases}
    \label{eq:scaled_huber}
\end{equation}
$e=\log(T_{p,i}/T_{o,i})$ is the log-duration ratio. The penalty is quadratic for small errors and linear for larger errors. The log-duration ratio measures relative rather than absolute timing error and gives equal penalties to reciprocal ratios, such as 0.80 and 1.25. We set the transition at 1.25 and use a timing weight of 5 (in m) in all three calibration methods. In an earlier calibration-only comparison, raising the weight from 5 to 20 reduced the mean absolute log-duration error from 0.0915 to 0.0730, but increased the full-stop position RMSE from 0.972 to 1.056 m. We retain the weight of 5 to keep reproducing position as a priority, while stopping time difference still needs to be penalised.

\subsection{Data preparation}
We use the TUMDOT-MUC dataset \citep{kutsch2024tumdot} for calibration. This dataset contains cycling trajectories recorded by drones in Munich, Germany. The localisation and object-dimension resolution is up to approximately 15–20 cm. 
\begin{figure}[pos=!tbp]
    \centering
    \includegraphics[width=0.8\linewidth]{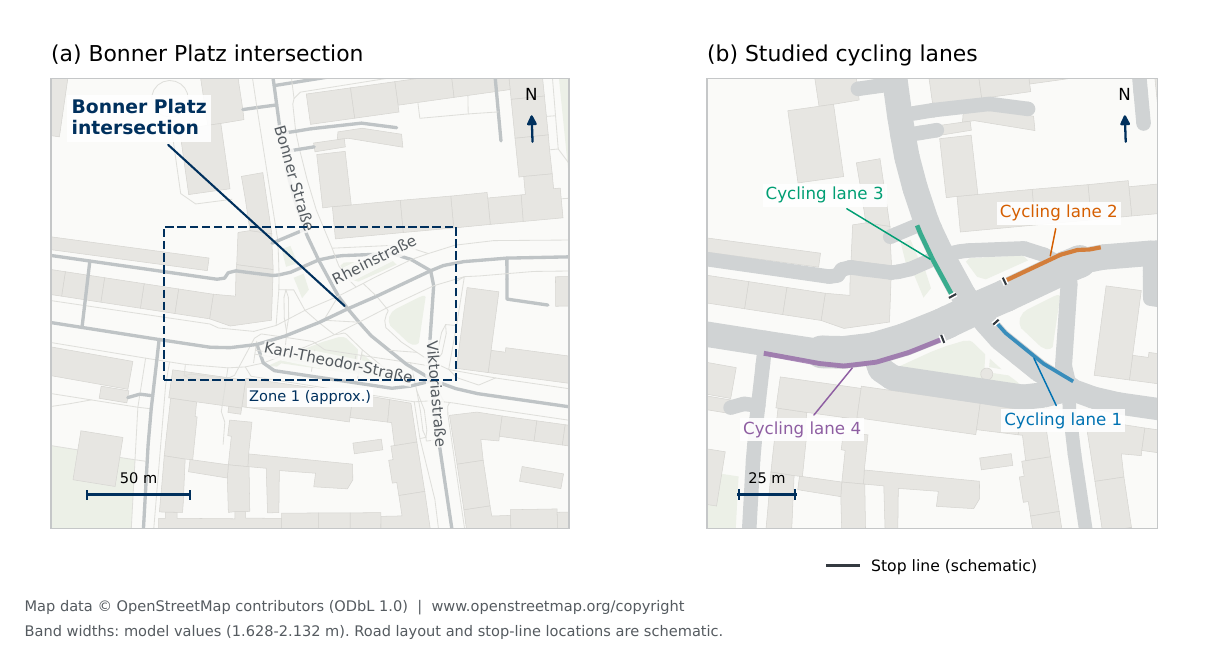}
    \caption{Study area at the Bonner Platz intersection, Munich. (a) Geographic context and (b) the four studied cycling lanes. Map data: \textcopyright{} OpenStreetMap contributors, ODbL 1.0 (https://www.openstreetmap.org/copyright).}
    \label{fig:intersection}
\end{figure}
We first selected bicycle tracks in zone 1 (Fig. \ref{fig:intersection}) from the dataset for deceleration-to-stop scenarios. Our script flagged a possible start when a moving cyclist's speed began to fall. It labelled the segment as a candidate if the speed remained near zero for several consecutive samples. Through manual video review, we used timestamps and the position of the script-selected deceleration trajectories to locate the cyclist and checked which cycling lane the cyclist slowed and stopped in. We retained only trajectories in which the cyclist stops near a mapped stop line at the Bonner Platz intersection. Then we kept trajectories without visible interaction with other road users. The start and end times are also manually validated and updated.

Subsequently, we checked the extracted deceleration-to-stop trajectories using speed profiles and trajectory plots. We compared the recorded speed with the speed derived from the displacement and excluded trajectories with unresolved tracking inconsistencies. Some trajectories included a speed increase during deceleration. For these trajectories, we retained only the final deceleration to rest after the speed increase ended. 

The initial split was made on 170 trajectories using three speed-profile clusters. Within each cluster, whole trajectories were randomly assigned to the calibration and validation sets at target proportions of 70\%, 30\%. This ensured that all three speed-profile clusters were represented in each set. During subsequent exclusion, retained trajectories kept their original assignments, leaving 76 for calibration and 31 for validation. The cycling lane widths used in the model ranged from 1.628 to 2.132 m. The length-weighted mean absolute centreline curvature ranged from 0.0041 to 0.0146 ${m}^{-1}$.

\subsection{Calibration and validation results}
Calibration results on 76 trajectories are shown in Table~\ref{tab:calibration}. As evaluation metrics, numerically successful trajectories are those for which the solver returned an accepted solution that passed the prescribed feasibility and validity checks.  Physical-time position RMSE compares the modelled and observed positions at the same elapsed time. Path-shape RMSE instead compares positions at the same fraction of the distance travelled along each path. Longitudinal, lateral and speed RMSEs measure errors in progress along the mapped centreline, lateral offset and speed, respectively, over the common time interval. The duration ratio is the modelled duration divided by the observed duration; values below one indicate an earlier modelled stop. All reported RMSEs and duration ratios are means of the per-trajectory values.

Both cluster-based methods fitted the calibration trajectories better than global calibration, supporting the use of cluster-specific cost weights for this dataset. The physical-time position RMSE achieve 1.282~m for global calibration (A), 0.972~m for speed-shape-based calibration (B), and 0.813~m for deceleration-rule-based calibration (C). B and C had similar path-shape RMSEs (0.315 and 0.312~m, respectively) and nearly identical lateral RMSEs. These similarities may partly reflect the spatial resolution of the observed data and the limited lateral movement in the selected deceleration-to-stop episodes.
 In contrast, longitudinal RMSE is lower for C than for B (0.763 versus 0.941~m), as is speed RMSE. This suggests that, on the calibration set, C better reproduced the cyclist’s progress along the route over time. Longitudinal RMSE is higher than lateral RMSE, indicating greater difficulty in reproducing the cyclist’s progress along the path.
\begin{table}
\centering
\caption{Calibration results on 76 trajectories. A: global calibration; B: speed-shape-based calibration; C: deceleration-rule-based calibration}
\label{tab:calibration}
\begin{tabular}{l l l l}\toprule
Metric & Calibration A & Calibration B & Calibration C \\\midrule

Numerically successful trajectories & 76/76 & 76/76 & 76/76 \\
Physical-time position RMSE (m)& 1.282 & 0.972 & 0.813 \\
Path-shape RMSE (m) & 0.330& 0.315& 0.312\\
Longitudinal RMSE (m) & 1.264 & 0.941 & 0.763 \\
Lateral RMSE (m) & 0.279 & 0.261 & 0.262 \\
Speed RMSE (m/s)& 0.396 & 0.317 & 0.275 \\
 Mean duration ratio& 0.963& 0.947&0.954\\ \bottomrule
\end{tabular}
\end{table}

Table~\ref{tab:test_result} reports the validation results for 31 trajectories. Both grouped methods have lower mean physical-time position RMSEs than global sharing. C achieves the lowest error (0.708~m), followed by B (0.867~m) and A (1.160~m). C also had the lowest overlap speed RMSE (0.240~m/s) and a mean duration ratio closest to one (0.948). 

The ordering of mean position RMSE is consistent with the calibration results  (Table~\ref{tab:calibration}). The fixed parameters therefore provide broadly comparable accuracy on the validation trajectories, and the advantage of cluster-based calibration is retained. Complete trajectory comparisons are provided in the supplementary material.
 
\begin{table}
\centering
\caption{Validation results on 31 trajectories.
A: global calibration; B: speed-shape-based calibration;
C: deceleration-rule-based calibration.}
\label{tab:test_result}
\begin{tabular}{lrrr}
\toprule
Metric & Validation A & Validation B & Validation C \\
\midrule
Numerically successful trajectories & 31/31 & 31/31 & 31/31 \\
Physical-time position RMSE (m) & 1.160 & 0.867 & 0.708 \\
Path-shape RMSE (m) & 0.353 & 0.350 & 0.343 \\
Longitudinal RMSE (m) & 1.160 & 0.829 & 0.627 \\
Lateral RMSE (m) & 0.296 & 0.294 & 0.285 \\
Speed RMSE (m/s)& 0.333 & 0.271 & 0.240 \\
Mean duration ratio & 0.922 & 0.916 & 0.948 \\
\bottomrule
\end{tabular}
\end{table}
\FloatBarrier
\section{Discussion} \label{Sec: Finding}
In this study, the influence of model parameters on the model behaviour is presented for a wide range of scenarios. In the \textbf{lane-keeping} and  \textbf{static} \textbf{obstacle avoidance scenario}, the weight of lane deviation cost significantly impacts the optimal trajectory. The trade-off between the lane deviation cost and safety cost influences avoidance patterns in complex obstacle scenarios. In the \textbf{acceleration} and \textbf{deceleration} scenarios, the simulation results demonstrate how the acceleration/deceleration cost weight, the efficiency cost weight, and the desired speed cost weight influence the deceleration strategy. Additionally, with consideration of the coupling of lateral and longitudinal movement, the framework exhibits a trade-off between speed and angular velocity due to centripetal acceleration cost in \textbf{turning} scenarios. Small-radius turns occasionally exhibit overshooting, where an excessive initial velocity causes the trajectory to exceed the curve before it readjusts. Furthermore, the centripetal acceleration cost weight affects cyclists' paths during turns, reflecting their tolerance for discomfort caused by centripetal forces. In the \textbf{traffic light} scenario, the resistance force factor from the traffic light, along with the duration of the red light, influences the deceleration and acceleration patterns. Notably, simulations show that cyclists begin accelerating before the red light ends.  In the \textbf{overtaking/following} scenario, a one-sided overtaking process was simulated. The various velocities of overtaken cyclists determine the initiation of overtaking behaviour as well as the trajectory and velocity planning during the overtaking process.

The calibrated Model~2 (Section~\ref{subsec:PlanningwithFixedTarget}) reproduced validation trajectories using shared cost weights without trajectory-specific refitting. Both cluster-based methods (B and C) had lower physical-time position RMSEs than global calibration (A), suggesting that cluster-specific weights can help represent differences between stopping manoeuvres. Longitudinal position errors remained larger than lateral errors, and modelled stopping durations tended to be shorter than observed. The model used observed initial and terminal states to generate an open-loop plan without feedback updates, which is behaviourally plausible for the deceleration-to-stop scenario. Cluster assignment also used observed deceleration features: the normalised speed profile for B, and mean deceleration and the midpoint speed ratio for C. These results therefore support conditional trajectory reproduction rather than prediction from the initial state alone.



\section{Conclusions} \label{Sec: Conclusions}

This paper developed a unified cyclist behaviour mathematical framework to simulate tactical and operational behaviours based on optimal control theory. 
The model can generate optimal acceleration and heading profiles from cyclists' perspective to minimise anticipated costs involving cycling rules, efficiency, safety, and comfort within a finite future. The model can simulate coupled longitudinal and lateral bicycle motions in a wide range of scenarios of lane-keeping, obstacle avoidance, turning, interaction with traffic lights, and overtaking. The model captures the influence of infrastructure (lane boundaries and turning radius) and traffic lights and moving obstacles. 
Overall, the unified tactical–operational framework offers an interpretable and physically consistent way to model cyclist behaviour at the trajectory level. By coupling manoeuvre-level decisions with operational control, it supports trajectory prediction, safety assessment, interaction modelling, and digital-twin applications, while providing behavioural insights that can inform the design of safer and more efficient cycling systems. 

Future work will further develop the current unified mathematical framework into an integrated cyclist behaviour simulation architecture to enable scenario transitions and adaptive model parametrisation. The framework will also be extended from open-loop optimal control to model predictive control to capture the feedback and replanning nature of cyclist behaviour in dynamic environments.  In addition, future work will consider multi-cyclist scenarios to extend the model towards complex interactive cyclist behaviour. 








\printcredits 
\section*{Declaration of generative AI and AI-assisted technologies in the writing process}
During the preparation of this work the authors used OpenAI Chat-GPT in order to improve languages in the writing process. After using this tool/service, the authors reviewed and edited the content as needed and take full responsibility for the content of the publication.
\section*{Declaration of competing interest}
The authors declare that they have no known competing financial interests or personal relationships that could have appeared to influence the work reported in this paper.
\section*{Data availability}
The data and code that support the findings of this study are available from the corresponding author upon reasonable request.

\section*{Acknowledgments}
This work is partly funded by the Federal Ministry for Digital and Transport (BMDV) project PrioBike-HH (FKZ: I6DKVMOOIB). We also acknowledge the use of data from the TUMDOT-MUC dataset \href{https://www.mos.ed.tum.de/en/vt/research/data-sets/tumdot-muc}{TUMDOT-MUC}.

\bibliographystyle{cas-model2-names}

\bibliography{references}


\section{Supplementary}
\begin{figure}[pos=!tbp]
  \centering
  \includegraphics[width=1\textwidth]{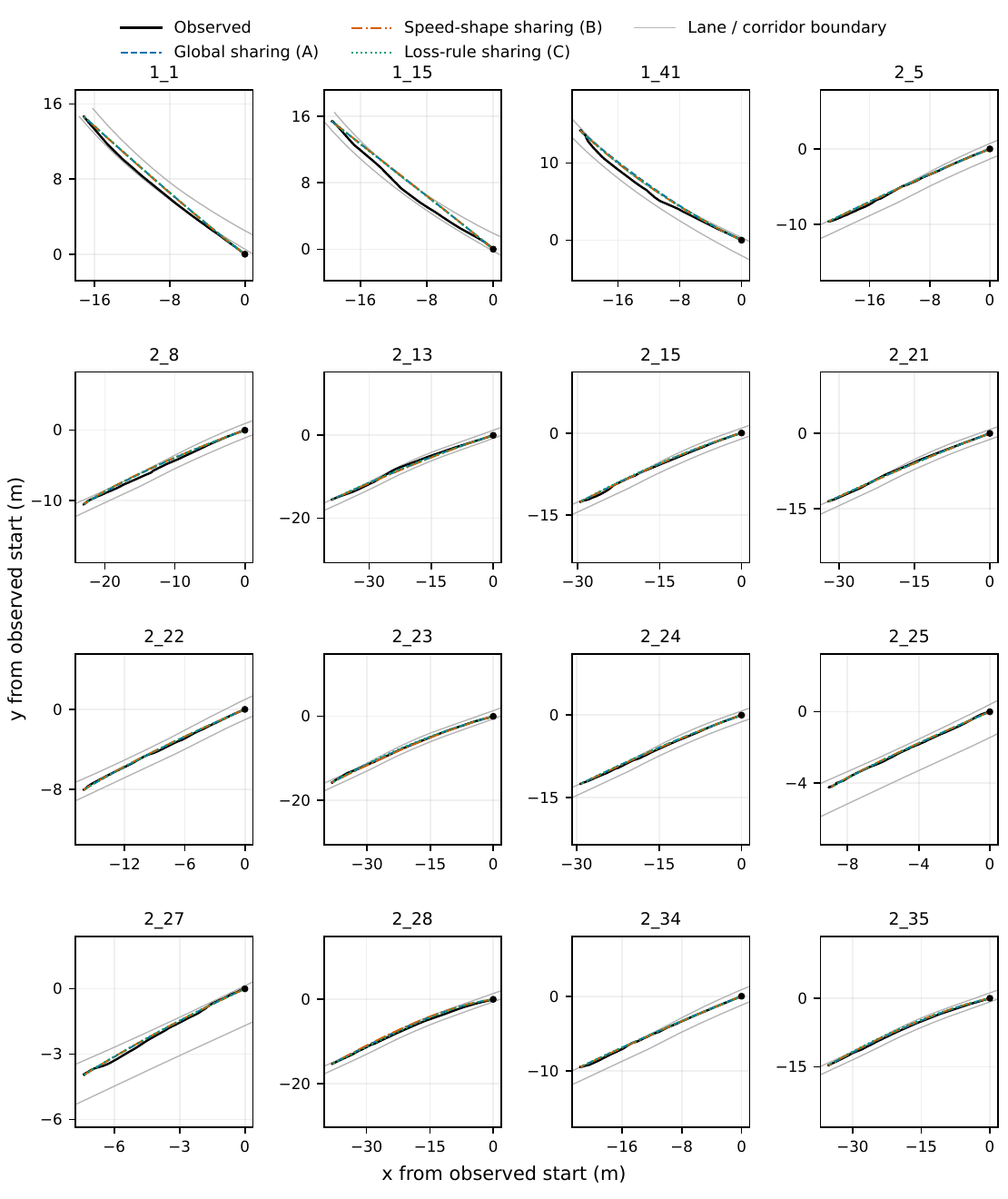}
  \caption{Observed and modelled spatial paths for the 31 validation trajectories (part 1 of 2). Light grey lines show the mapped lane boundaries.\label{fig:test_position1}}
\end{figure}
\begin{figure}[pos=!tbp]
  \centering
  \includegraphics[width=1\textwidth]{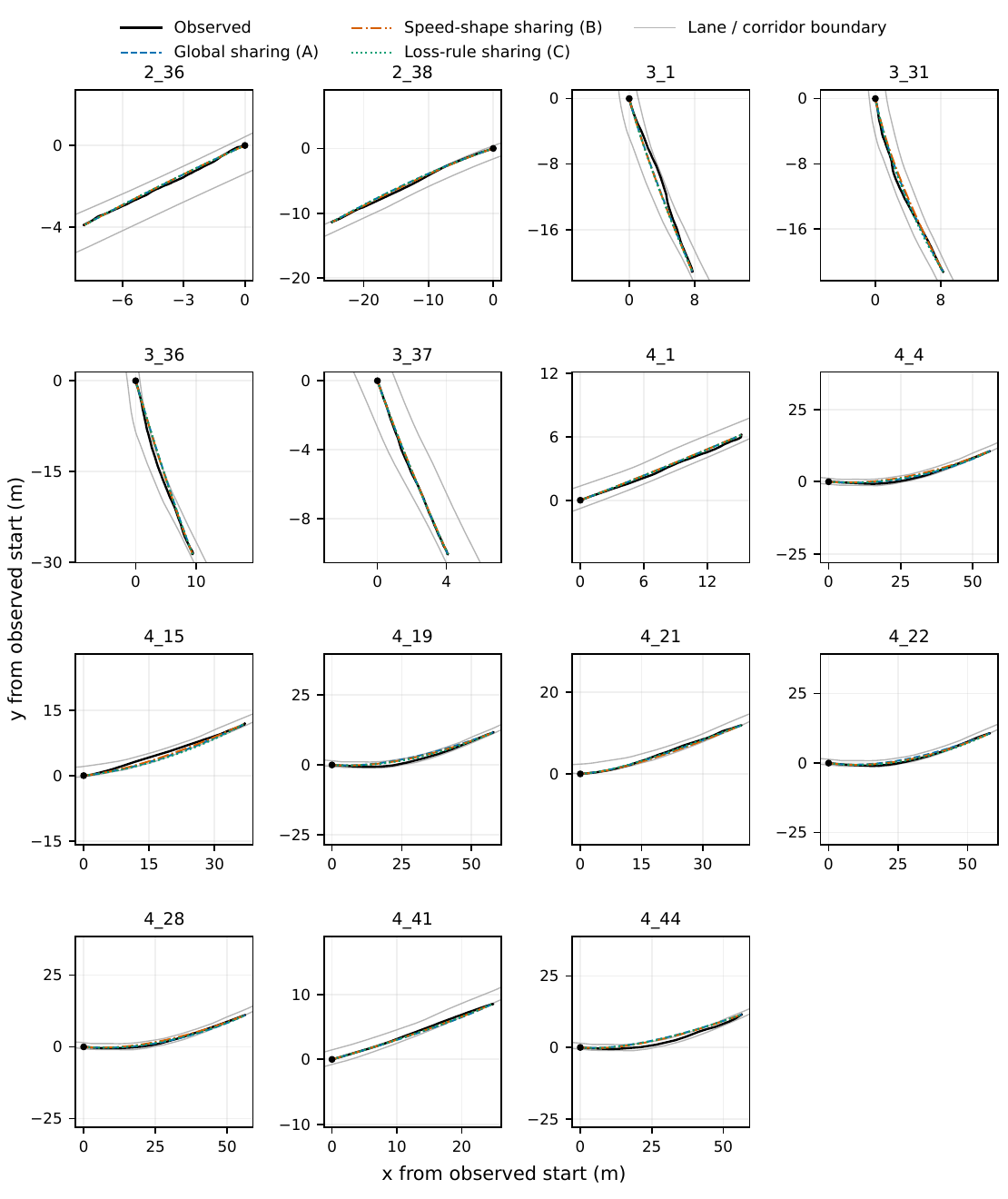}
  \caption{Observed and modelled spatial paths for the validation trajectories (part 2 of 2).\label{fig:test_position2}}
\end{figure}
\begin{figure}[pos=!tbp]
  \centering
  \includegraphics[width=1\textwidth]{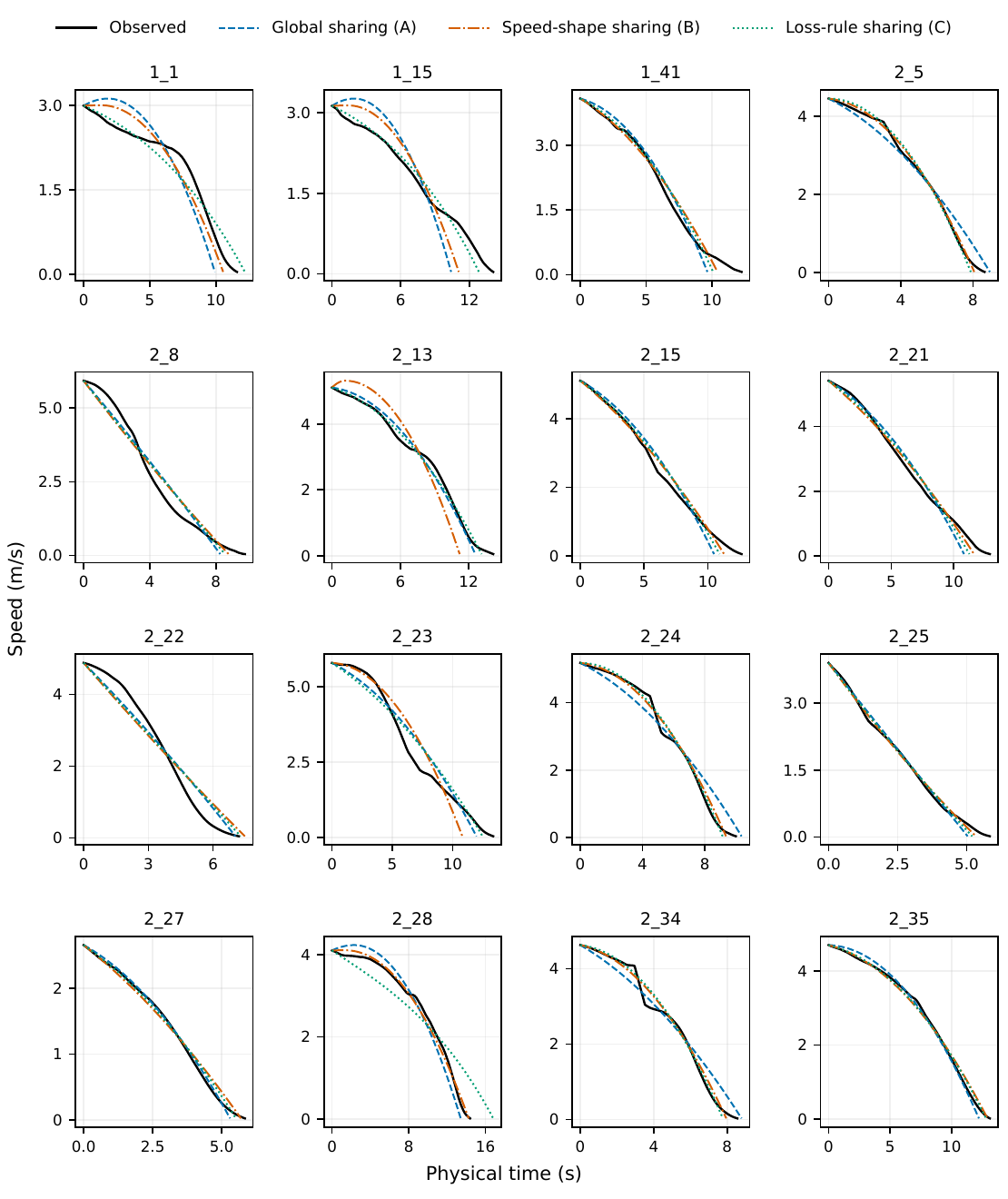}
  \caption{Observed and modelled speed profiles for the 31 validation trajectories (part 1 of 2). \label{fig:test_speed1}}
\end{figure}
\begin{figure}[pos=!tbp]
  \centering
  \includegraphics[width=1\textwidth]{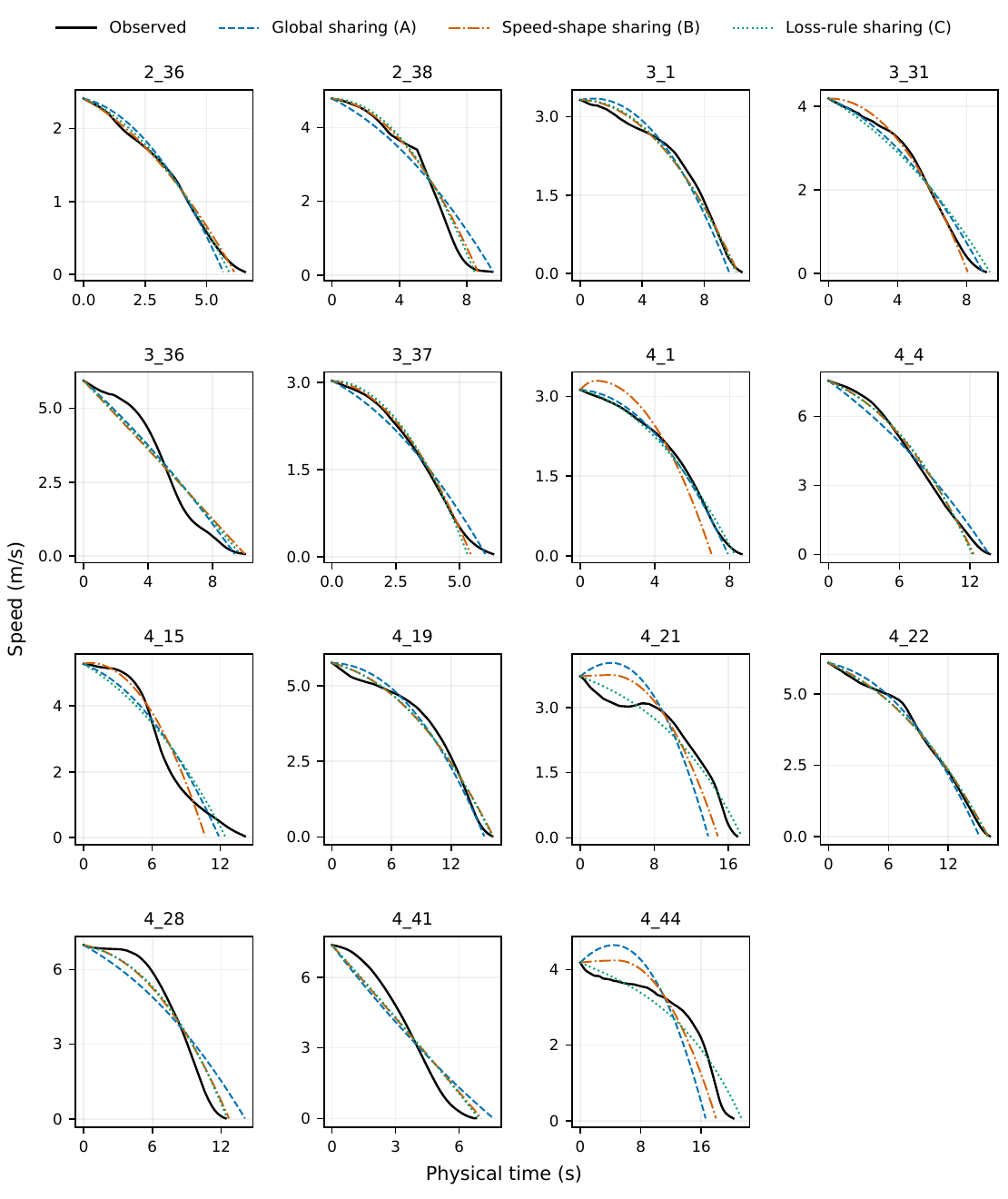}
  \caption{Observed and modelled speed profiles for the validation trajectories (part 2 of 2). \label{fig:test_speed2}}
\end{figure}
\end{document}